\documentclass[a4paper,USenglish,cleveref,autoref,thm-restate]{lipics-v2021}

\nolinenumbers
\hideLIPIcs

\usepackage{booktabs}
\usepackage{tikz}
\usetikzlibrary{arrows.meta,positioning}

\newcommand{\AP}{\mathrm{AP}}
\newcommand{\F}{\mathop{\kern0pt\mathbf{F}}\nolimits}
\newcommand{\G}{\mathop{\kern0pt\mathbf{G}}\nolimits}
\newcommand{\U}{\mathbin{\mathbf{U}}}
\newcommand{\X}{\mathop{\kern0pt\mathbf{X}}\nolimits}
\newcommand{\nat}{\mathbb{N}}
\newcommand{\K}{\mathcal{K}}
\newcommand{\M}{\mathcal{M}}
\newcommand{\inc}{\mathsf{inc}}
\newcommand{\dec}{\mathsf{dec}}
\newcommand{\sysD}{\mathsf{D}}
\newcommand{\gap}{\mathit{gap}}
\newcommand{\one}{\mathit{one}}
\newcommand{\move}{\mathit{move}}
\newcommand{\step}{\mathit{step}}
\newcommand{\init}{\mathit{init}}
\newcommand{\exec}{\mathit{exec}}
\newcommand{\same}{\mathit{same}}
\newcommand{\num}{\mathit{num}}
\newcommand{\tab}{\mathit{tab}}
\newcommand{\suc}{\mathit{succ}}
\newcommand{\NP}{\mathsf{NP}}
\newcommand{\PSPACE}{\mathsf{PSPACE}}
\newcommand{\NEXPTIME}{\mathsf{NEXPTIME}}
\newcommand{\EXPSPACE}{\mathsf{EXPSPACE}}
\newcommand{\TWOEXPTIME}{\mathsf{2EXPTIME}}

\newcommand{\bars}[4]{\pgfmathtruncatemacro{\tot}{#3+#4}\ifnum#3>0 \foreach \i in {1,...,#3} {\filldraw (#1+\i*0.30,#2) rectangle ++(0.24,0.24);} \fi
  \ifnum\tot>#3 \pgfmathtruncatemacro{\st}{#3+1}\foreach \i in {\st,...,\tot} {\draw (#1+\i*0.30,#2) rectangle ++(0.24,0.24);} \fi}
\newcommand{\darkcell}[2]{\filldraw (#1,#2) rectangle ++(0.24,0.24);}
\newcommand{\lightcell}[2]{\draw (#1,#2) rectangle ++(0.24,0.24);}
 
\title{Satisfiability of Depth-One HyperLTL}
\author{Bhumika Mittal}{School of Computer Science, Georgia Tech, USA}{}{}{}

\authorrunning{B. Mittal}
\Copyright{Bhumika Mittal}



\AtBeginDocument{\hypersetup{pdfsubject={}}}

\begin{document}

\maketitle

\begin{abstract}
HyperLTL extends linear temporal logic with quantifiers over traces, and it can express information-flow policies and other properties that relate several executions of a system. A model of a HyperLTL sentence is a set of traces that satisfies it. It is undecidable whether a given sentence has a model, and it is also undecidable whether some finite-state system satisfies it. Mascle and Zimmermann therefore studied depth-one sentences, which use only the temporal operators $\F$ and $\G$ and do not nest them. They left two questions open. Is finite-state satisfiability decidable for depth-one sentences? How hard is satisfiability with a single universal quantifier, which they proved decidable?

We answer both questions. Finite-state satisfiability is undecidable, even for sentences of the form $\forall x\,\forall y\,\exists z.\,\psi$ that are known to have a model. Satisfiability with a single universal quantifier is $\TWOEXPTIME$-complete. It is already $\TWOEXPTIME$-hard for the prefix $\forall\exists\exists$, and it is $\EXPSPACE$-complete for the prefix $\forall\exists$. We also determine the complexity of satisfiability by arbitrary and by finite sets of traces for every fixed quantifier prefix.

The set of traces of a finite-state system is closed, that is, it contains every trace whose finite prefixes all occur in the set. To prove undecidability, we construct sentences that have a closed model only if a given two-counter machine halts. We show that, over all closed sets, satisfiability of depth-one sentences is equivalent to truth in second-order arithmetic. If such traces may be missing, depth-one sentences behave like first-order logic. For this case, we give a sound and complete finitary proof system and prove that satisfiability is $\Pi^0_1$-complete.
 \end{abstract}

\section{Introduction}
\label{sec:intro}

Linear temporal logic (LTL)~\cite{Pnueli77} specifies a system by properties of its individual runs. Some requirements relate several runs to each other. Consider a deterministic program with a public input, a secret input, and a public output. If two runs receive the same public input and produce different public outputs, then the output depends on the secret, and an observer of the public part learns something about the secret. Neither run is wrong on its own. The policy that rules out such leaks is \emph{noninterference}~\cite{GoguenM82}, and properties that relate several runs are called \emph{hyperproperties}~\cite{ClarksonS10}.

HyperLTL~\cite{ClarksonFKMRS14} is a temporal logic for hyperproperties. It represents a run by a \emph{trace}, which is an infinite sequence that records the propositions that hold at each position, and it extends LTL with quantifiers over traces. The sentence
\begin{equation}
  \label{eq:noninterference}
  \forall x\,\forall y.\;\; \G \bigwedge_{i\in I} (i_x \leftrightarrow i_y) \;\longrightarrow\; \G\,(o_x \leftrightarrow o_y)
\end{equation}
expresses noninterference, where $I$ is the set of public inputs and $o$ is the public output. The variables $x$ and~$y$ range over the traces of a system. The atom $i_x$ states that the proposition $i$ holds on the trace~$x$, and $\G$ means ``at every position'', as in LTL.

\subparagraph*{Satisfiability.}
A set of traces in which a sentence is true is a \emph{model} of the sentence. A specification without a model is contradictory, and a specification with models can still have no implementation with finitely many states. Before a system is verified, one therefore asks whether the specification has a model, and whether the set of traces of some finite-state system is a model. The first problem is \emph{satisfiability}, and the second is \emph{finite-state satisfiability}. The comparison of two policies leads to the second problem as well, because a policy $\varphi$ implies a policy $\varphi'$ on all finite-state systems if and only if $\varphi\land\lnot\varphi'$ is not finite-state satisfiable. Both problems are undecidable for HyperLTL~\cite{FinkbeinerH16,FortinKTZ25}.

\subparagraph*{Depth-one sentences.}
Mascle and Zimmermann~\cite{MascleZ20} therefore study \emph{depth-one sentences}, which use only the temporal operators $\F$ (``at some position'') and $\G$ and do not nest them. Sentence~\eqref{eq:noninterference} has this form, and so do most information-flow policies that have been expressed in HyperLTL~\cite{MascleZ20}. They prove that satisfiability of depth-one sentences is undecidable for the quantifier prefixes in $\forall\forall\exists^*$ and decidable in nondeterministic doubly exponential time for the prefixes in $\exists^*\forall\exists^*$, which have a single universal quantifier. For finite-state satisfiability, they prove a nonelementary lower bound. They leave two questions open.
\begin{enumerate}
  \item Is it decidable whether some finite-state system satisfies a given depth-one sentence?
  \item What is the exact complexity of satisfiability for the prefixes in $\exists^*\forall\exists^*$?
\end{enumerate}
We answer both questions. We prove that finite-state satisfiability is undecidable (Theorem~\ref{thm:intro}) and that satisfiability for the prefixes in $\exists^*\forall\exists^*$ is $\TWOEXPTIME$-complete (Theorem~\ref{thm:prefix}). We also determine the complexity of satisfiability for four classes of models (Table~\ref{tab:classes}), and for every fixed prefix, we determine the complexity of satisfiability by arbitrary and by finite sets of traces (Table~\ref{tab:prefix}).

\subparagraph*{Finite-state systems and limits.}
For LTL, the two problems coincide, because every satisfiable formula has an ultimately periodic model~\cite{SistlaC85}. For HyperLTL, they differ. The sentence
\begin{equation}
  \label{eq:strict}
  \forall x\,\exists y.\;\; \G(a_x \to a_y) \;\land\; \F(\lnot a_x \land a_y)
\end{equation}
requires for every trace $x$ a trace $y$ on which $a$ holds at all positions at which it holds on~$x$, and at some further position. The traces on which $a$ holds for finitely many steps and never again form a model, because for each of them there is one on which $a$ holds one step longer.

No finite-state system satisfies sentence~\eqref{eq:strict}~\cite{MascleZ20}. To see what goes wrong, consider a finite-state system that has all traces of this model. It can make $a$ true for arbitrarily many steps. It has only finitely many states, and it can therefore also make $a$ true forever. The trace on which $a$ holds forever violates the sentence, because no trace has $a$ at a further position. This trace is a \emph{limit} of the other traces, which means that each of its finite prefixes is also a prefix of one of them. A set of traces that contains all its limits is called \emph{closed}. The set of traces of every finite-state system is closed, and so is every finite set of traces. Sentence~\eqref{eq:strict} has models, but no closed model (Proposition~\ref{prop:separation}). The reason is that every nonempty closed set contains a trace whose sequence of truth values for~$a$ is lexicographically greatest, with true above false~\cite{MascleZ20}. No trace of the set has $a$ at all positions of this trace and at a further one, because its sequence would be greater.

\subparagraph*{Finite-state satisfiability.}
Our answer to the first question uses limits in the same way. We reduce from the halting problem for machines with two counters, which is undecidable~\cite{Minsky67}. An instruction of such a machine adds one to a counter, or it tests a counter for zero and subtracts one if the counter is positive.

\begin{theorem}
  \label{thm:intro}
  For every two-counter machine $\M$ one can compute a satisfiable depth-one sentence $\varphi_\M$ of the form $\forall x\,\forall y\,\exists z.\,\psi$, with quantifier-free $\psi$, such that $\varphi_\M$ is finite-state satisfiable if and only if $\M$ halts.
\end{theorem}

If $\M$ halts, then finitely many traces form a model of~$\varphi_\M$, and they are the traces of a finite-state system. If $\M$ runs forever, then $\varphi_\M$ has no closed model. Our reduction therefore also proves undecidability for \emph{finite satisfiability}, which asks whether a finite set of traces is a model. Both problems are $\Sigma^0_1$-complete, that is, complete for the recursively enumerable problems. For a tool, this means that a search through all finite-state systems finds a model if one exists, because it is decidable whether a finite-state system satisfies a sentence~\cite{ClarksonFKMRS14}. No algorithm detects in all cases that none exists, even if the sentence is known to have a model.

\subparagraph*{Closed sets and arbitrary sets.}
The closed sets are exactly the sets of traces of finitely branching systems, which may have infinitely many states~\cite{FortinKTZ25}. Our second theorem shows that satisfiability over closed sets is equivalent to truth in second-order arithmetic.

\begin{restatable}{theorem}{thmclosed}
  \label{thm:closed}
  The following problems can be reduced to each other by computable functions.
  \begin{enumerate}[(a)]
    \item Is a given sentence of second-order arithmetic true?
    \item Does a given depth-one sentence have a closed model?
    \item Does a given HyperLTL sentence have a closed model?
  \end{enumerate}
\end{restatable}

Second-order arithmetic has quantifiers over natural numbers and over sets of natural numbers. Truth in second-order arithmetic is much harder than the halting problem. No algorithm enumerates its true sentences, and no algorithm enumerates its false sentences.

Why can HyperLTL express statements of second-order arithmetic? Positions are natural numbers, and a proposition holds on a trace at some set of positions. A trace therefore describes a set of natural numbers, and a quantifier over traces acts as a quantifier over sets of natural numbers. Two difficulties remain. A model may lack the traces for most sets, and a depth-one sentence cannot add or multiply positions. Limits help with both. We construct a single depth-one sentence whose closed models all represent the natural numbers with addition and multiplication and contain a trace for every set of natural numbers.

Fortin et al.~\cite{FortinKTZ25} proved the corresponding equivalence for the branching-time logic HyperCTL$^*$, with sentences that use the operators next and until and nest them. The equivalence of (b) and~(c) concerns reductions by computable functions. It does not compare what the two kinds of sentences can express, and it gives no finer complexity bounds.

\begin{table}
  \caption{Satisfiability of HyperLTL sentences for four classes of models. Bold entries are proved in this paper. For arbitrary sets, we prove the upper bound $\Pi^0_1$, and the lower bound was known~\cite{MascleZ20}. ``SOA'' stands for truth in second-order arithmetic. The last column states whether the depth-one sentences that are true in all models of the class have a sound and complete finitary proof system.}
  \label{tab:classes}
  \centering
  \begin{tabular}{llll}
    \toprule
    Models & Full HyperLTL & Depth-one sentences & Proof system\\
    \midrule
    Arbitrary sets & $\Sigma^1_1$-complete~\cite{FortinKTZ25} & \textbf{$\boldsymbol{\Pi^0_1}$-complete} & \textbf{Yes}\\[2pt]
    Closed sets & \textbf{Equivalent to SOA} (cf.~\cite{FortinKTZ25}) & \textbf{Equivalent to SOA} & \textbf{No}\\[2pt]
    Finite-state systems & $\Sigma^0_1$-complete~\cite{FinkbeinerH16,FinkbeinerRS15,FortinKTZ25} & \textbf{$\boldsymbol{\Sigma^0_1}$-complete} & \textbf{No}\\[2pt]
    Finite sets & $\Sigma^0_1$-complete~\cite{MascleZ20,FortinKTZ25} & \textbf{$\boldsymbol{\Sigma^0_1}$-complete} & \textbf{No}\\
    \bottomrule
  \end{tabular}
\end{table}
 
If limits may be missing, depth-one sentences behave like first-order logic, in which $\F$ is an existential quantifier over positions. For this case, we give a sound and complete finitary proof system (Theorem~\ref{thm:system}). Every sentence without a model then has a finite refutation. We conclude that satisfiability by arbitrary sets of traces is $\Pi^0_1$-complete, that is, complete for the complements of the recursively enumerable problems (Theorem~\ref{thm:arbitrary}). The lower bound follows from the reduction of Mascle and Zimmermann~\cite{MascleZ20}. Table~\ref{tab:classes} compares the four classes of models. For finite sets and finite-state systems, a model is a certificate that an algorithm can check, and for arbitrary sets, a refutation is one. For closed sets, neither answer has such a certificate.

\subparagraph*{Quantifier prefixes.}
The sentences $\varphi_\M$ have the prefix $\forall\forall\exists$, and the second question concerns the prefixes with one universal quantifier. We classify all fixed prefixes for arbitrary and for finite sets of traces.

\begin{restatable}{theorem}{thmprefix}
  \label{thm:prefix}
  Let $w$ be a nonempty quantifier prefix. For depth-one sentences with the prefix~$w$, satisfiability, finite satisfiability, and finite-state satisfiability have the complexity stated in \cref{tab:prefix}, which gives only a lower bound in two cases. The upper bounds of case~(b) also hold if $l$ is part of the input, and those of case~(c) also hold if $l$ and~$k$ are.
\end{restatable}

\begin{table}[htb]
  \centering
  \caption{Satisfiability of depth-one sentences with a fixed prefix~$w$, where $l,m\geq 0$. The propositions are part of the input. Case~(d) consists of the prefixes with $\forall\forall\exists$ or $\forall\exists\forall$ as a subsequence. For arbitrary sets, decidability in cases (b) and~(c) and undecidability for $\forall\forall\exists^*$ were known~\cite{MascleZ20}.}
  \label{tab:prefix}
  \begin{tabular}{@{}llll@{}}
    \toprule
    Prefix $w$ & Arbitrary sets & Finite sets & Finite-state systems \\
    \midrule
    (a)\; $\exists^l\forall^m$ & $\NP$-complete & $\NP$-complete & $\NP$-complete \\
    (b)\; $\exists^l\forall\exists$ & $\EXPSPACE$-complete & $\EXPSPACE$-complete & Open ($\EXPSPACE$-hard) \\
    (c)\; $\exists^l\forall\exists^k$, $k\ge 2$ & $\TWOEXPTIME$-complete & $\TWOEXPTIME$-complete & Open ($\TWOEXPTIME$-hard) \\
    (d)\; All other prefixes & $\Pi^0_1$-complete & $\Sigma^0_1$-complete & $\Sigma^0_1$-complete \\
    \bottomrule
  \end{tabular}
\end{table}
 
Our classification shows that satisfiability and finite satisfiability are decidable for the same prefixes, which are the prefixes that contain neither $\forall\forall\exists$ nor $\forall\exists\forall$ as a subsequence. For the other prefixes, the two problems differ in what an algorithm can enumerate. For arbitrary sets, it can enumerate the sentences without a model, and for finite sets, it can enumerate the sentences with a model. By case~(c), satisfiability for the prefixes in $\exists^*\forall\exists^*$ is $\TWOEXPTIME$-complete, and it is $\TWOEXPTIME$-hard already for the prefix $\forall\exists\exists$. This answers the second question. The algorithm of Mascle and Zimmermann~\cite{MascleZ20} can be made deterministic, which gives the upper bound for arbitrary sets. The matching lower bound, the bounds for the prefix $\forall\exists$, and the bounds for finite sets are new. In cases (b) and~(c), each trace needs \emph{witnesses}, which are the traces for the existential variables, and each witness needs witnesses of its own. For the upper bounds, we adapt a game on populations of tokens due to Bertrand et al.~\cite{BertrandDGGP19}. For the lower bounds, we encode Turing machines with exponential space, deterministic for one witness and alternating for two. For finite-state systems, cases (b) and~(c) remain open, even for the prefix $\forall\exists$. Table~\ref{tab:prefix} does not list closed sets. The result of case~(a) and the lower bounds for finite-state systems also hold for them, but we do not know the exact complexity in cases (b) to~(d).

\subparagraph*{Two obstacles.}
The sentence $\varphi_\M$ must describe counters that increase and decrease by one, and two properties of depth-one sentences stand in the way. First, a depth-one sentence cannot say ``next''. Apart from position zero, it only observes which propositions hold together at some position, and it can therefore neither refer to the position after a given one nor count positions. Second, a depth-one sentence cannot state that a run is finite. Over arbitrary sets of traces, depth-one sentences are compact, as first-order logic is, and a sentence that has models with arbitrarily many values of a counter also has a model with infinitely many (Corollary~\ref{cor:finiteness}). We overcome the first obstacle with comparisons of sets. For the second, the sentence does not exclude infinite runs itself. The limits in a closed model do.

\subparagraph*{Chains and gaps.}
For a proposition $a$ and a trace~$t$, let $S_a(t)$ be the set of positions at which $a$ holds on~$t$. The formula $\G(a_x\to a_y)$ states that $S_a(x)$ is a subset of~$S_a(y)$, and sentence~\eqref{eq:strict} requires for every set a strictly larger set. A \emph{chain} is a collection of sets such that of any two of them, one contains the other. In the chain $\emptyset\subsetneq\{1\}\subsetneq\{1,2\}\subsetneq\{1,2,3\}$, each set can represent the number of smaller sets~\cite{MascleZ20}. A sentence cannot name these positions, however. To add one, it must refer to the next set of the chain, and it can only compare sets.

\begin{figure}[ht]
  \centering
  \begin{tikzpicture}[x=1cm,y=1cm,font=\small]
    \node[anchor=east] at (0,2.63) {$t_0$};  \bars{0}{2.5}{0}{1}
    \node[anchor=east] at (0,2.13) {$t_1$};  \bars{0}{2.0}{1}{1}
    \node[anchor=east] at (0,1.63) {$t_2$};  \bars{0}{1.5}{2}{1}
    \node[anchor=east] at (0,1.13) {$t_3$};  \bars{0}{1.0}{3}{1}
    \node at (-0.2,0.72) {$\vdots$};
    \node[anchor=east] at (0,0.13) {$s$};    \bars{0}{0}{11}{0}
    \node at (3.9,0.13) {$\cdots$};
    \darkcell{5.2}{2.5}
    \node[anchor=west] at (5.55,2.63) {A position in the set $S$ of the trace};
    \lightcell{5.2}{2.0}
    \node[anchor=west] at (5.55,2.13) {A position in the gap $S^+\setminus S$ of the trace};
    \node[anchor=west,align=left] at (5.1,0.4)
      {The gap moves to the right.\\ On the limit $s$, no position is left for it.};
  \end{tikzpicture}
  \caption{Traces $t_0,t_1,t_2,\dots$ with increasing sets and their limit~$s$.}
  \label{fig:limit}
\end{figure}
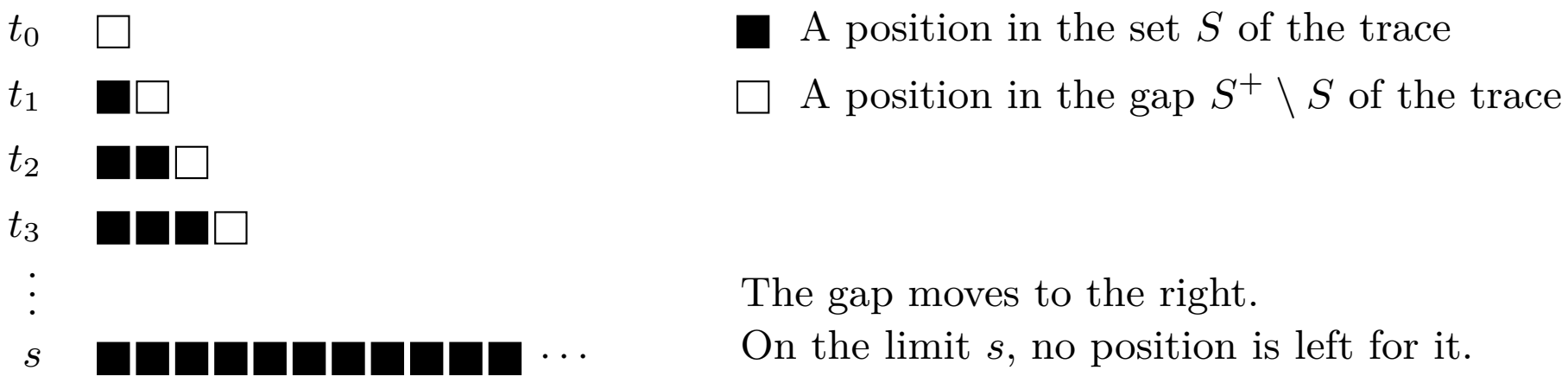

For this purpose, we give each trace a set $S$ in the chain and a larger set~$S^+$. Our sentence requires that every set in the chain is contained in $S$ or contains~$S^+$. No set of the chain then lies strictly between $S$ and~$S^+$, and a trace whose set is $S^+$ represents the next number. We call $S^+\setminus S$ the \emph{gap} of the trace, and the sentence requires that no gap is empty. The traces $t_0,\dots,t_3$ in \cref{fig:limit} meet these requirements, and so do chains of every finite length.

Now suppose that the chain is infinite, and that the sets of the traces $t_0,t_1,t_2,\dots$ become larger and larger. Each gap is contained in all later sets. The gaps are therefore disjoint, and every position lies in at most one of them. A closed model contains a limit $s$ of these traces. On~$s$, no position is left for the gap, and $s$ violates the sentence. The same argument applies if the sets become smaller and smaller. In a closed model, the chain is therefore finite, although the sentence does not bound its length. We call this result the Gap Lemma (Lemma~\ref{lem:gap}). Closed sets are compact in another sense, because every sequence of their traces has a limit in the set. The gap condition uses this compactness of the models to express what the compactness of the logic rules out.

\subparagraph*{Halting and arithmetic.}
We use finite chains with gaps as counters. In a model of~$\varphi_\M$, each trace represents a configuration of~$\M$ by two such counters, and a third counter is a clock that increases with every step. The sentence requires that every trace has a successor according to the instructions of~$\M$ or represents a halting configuration. In a closed model, the chain of the clock is finite, and every sequence of successors therefore ends in a halting configuration.

For Theorem~\ref{thm:closed}, we let the chain represent all natural numbers, and only the traces that are marked as numbers must have a gap. Limits serve two other purposes there. They exclude numbers beyond $0,1,2,\dots$, which no first-order axioms can exclude, because the axioms place the limit of the traces for $0,1,2,\dots$ above all numbers and leave no room for a further number below it. Limits also provide the sets of numbers. Our axioms require a trace for every finite set, and the traces for $\{0\}$, $\{0,2\}$, $\{0,2,4\}$, and so on have a limit, which represents the set of all even numbers.

\subparagraph*{Related work.}
Clarkson et al.~\cite{ClarksonFKMRS14} introduced HyperLTL and proved that model checking is decidable, and Finkbeiner et al.~\cite{FinkbeinerRS15} gave an automata-based algorithm. Satisfiability is undecidable for $\forall\exists$ sentences and decidable for $\exists^*\forall^*$ sentences~\cite{FinkbeinerH16}, and it is $\Sigma^1_1$-complete~\cite{FortinKTZ25}. Finite-state satisfiability is $\Sigma^0_1$-complete for full HyperLTL~\cite{FinkbeinerH16,FinkbeinerRS15,FortinKTZ25}, by a proof with nested temporal operators whose sentences either have a finite-state model or no model at all. The decidability result of Mascle and Zimmermann~\cite[Theorem~11]{MascleZ20} also allows next operators in front of Boolean combinations of atoms. These operators can be removed in polynomial time~\cite[Lemma~10]{MascleZ20}, and case~(c) of Theorem~\ref{thm:prefix} therefore applies to their fragment as well.

Theorem~\ref{thm:intro} also follows from earlier work by two shorter arguments. For the first, Mascle and Zimmermann~\cite{MascleZ20} construct for each machine a sentence that has no model if the machine halts and a finite-state model if the machine runs forever through finitely many configurations. No algorithm can tell these two kinds of machines apart, and finite-state satisfiability is therefore undecidable. With the recursion theorem, this argument also yields satisfiable sentences (Appendix~\ref{sec:every}). The second argument translates first-order sentences with the prefix $\forall\forall\exists$ into depth-one sentences. For these first-order sentences, satisfiability in finite structures is undecidable by a theorem of Goldfarb~\cite{Goldfarb84} (Appendix~\ref{sec:fo}). Our proof describes the run of a machine directly, and the construction for second-order arithmetic uses the same chains.

Theorem~\ref{thm:closed} differs from the result of Fortin et al.~\cite[Theorem~5.9]{FortinKTZ25} for HyperCTL$^*$ in the logic and in the proof. In their proof, a number is a position of a trace, which formulas with next, until, and nested operators single out. Sets of numbers are the paths of a binary tree, which requires quantification over paths in the scope of a temporal operator. Their sentence for addition and multiplication is a HyperLTL sentence whose only model is a closed set. Depth-one sentences cannot refer to a particular position. Our numbers are the sets of a chain, and limits are needed both to exclude nonstandard numbers and to obtain the infinite sets. \Cref{sec:discussion} discusses further related logics.
  \section{Preliminaries}
\label{sec:prelim}

\subsection{Depth-one HyperLTL}

Let $\AP$ be a finite set of propositions, which may depend on the given sentence. A \emph{letter} is a subset of $\AP$, and a \emph{trace} is an infinite sequence $t=t(0)\,t(1)\,t(2)\cdots$ of letters. A proposition $a$ \emph{holds} at position $j$ of $t$ if $a\in t(j)$. The \emph{$a$-set} of $t$ is the set $S_a(t)$ of all positions at which $a$ holds.

\begin{definition}[Depth-one sentences]
  An \emph{atom} $a_x$ consists of a proposition $a$ and a trace variable~$x$. A \emph{depth-one formula} is a Boolean combination of formulas $\F\beta$ and $\beta$, where $\beta$ is a Boolean combination of atoms. A \emph{depth-one sentence} has the form $Q_1x_1\cdots Q_lx_l.\,\psi$ with $l\geq 1$, where each $Q_i$ is a quantifier $\forall$ or $\exists$, the variables $x_1,\dots,x_l$ are distinct, and $\psi$ is a depth-one formula over these variables. The sequence $Q_1\cdots Q_l$ is the \emph{prefix} of the sentence, and $\psi$ is its \emph{body}. We write $\G\beta$ for $\lnot\F\lnot\beta$.
\end{definition}

\begin{definition}[Truth]
  A depth-one sentence is evaluated in a nonempty set $T$ of traces, and its quantifiers range over~$T$. When each variable stands for a trace, the atom $a_x$ holds at position $j$ if $a$ holds at position $j$ of the trace~$x$. The formula $\F\beta$ is true if $\beta$ holds at some position $j\geq 0$. A formula $\beta$ outside of $\F$ is true if it holds at position~$0$. If a sentence $\varphi$ is true in $T$, we write $T\models\varphi$ and call $T$ a \emph{model} of~$\varphi$.
\end{definition}

All sets of traces in this paper are nonempty. The formula $\G\beta$ is true if $\beta$ holds at every position. All traces are read in parallel, because $\beta$ is evaluated at the same position of all traces. The set of depth-one sentences is denoted by $\mathrm{HyperLTL}^1(\F,\G)$ in~\cite{MascleZ20}. Full HyperLTL also contains the operators next and until, and its operators can be nested~\cite{ClarksonFKMRS14}.

\subsection{Set notation}

What can a depth-one formula observe on the traces $t_1,\dots,t_l$ that its variables stand for? The \emph{column} of these traces at position $j$ is the tuple $(t_1(j),\dots,t_l(j))$ of their letters at this position.

\begin{lemma}
  \label{lem:columns}
  The truth of a depth-one formula for the traces $t_1,\dots,t_l$ depends only on their column at position~$0$ and on the set of their columns at all positions.
\end{lemma}

\begin{proof}
  A formula $\beta$ outside of $\F$ depends on the column at position~$0$. A formula $\F\beta$ is true if and only if some column satisfies~$\beta$.
\end{proof}

In particular, the truth does not depend on the order of the positions. If the positions of all traces are permuted in the same way, with position~$0$ fixed, then every depth-one formula keeps its truth value. Of a proposition~$a$ on a trace, a formula therefore sees only the $a$-set, and most formulas in this paper compare such sets. We write them in the language of sets:
\begin{align*}
  a_x\subseteq b_y &\quad\text{stands for}\quad \G(a_x\to b_y), & a_x=b_y &\quad\text{stands for}\quad \G(a_x\leftrightarrow b_y),\\
  a_x\subsetneq b_y &\quad\text{stands for}\quad \G(a_x\to b_y)\land\F(\lnot a_x\land b_y), & a_x=\emptyset &\quad\text{stands for}\quad \G\lnot a_x.
\end{align*}
The formulas $a_x\neq b_y$ and $a_x\neq\emptyset$ are negations of these. For example, $a_x\subseteq b_y$ is true if and only if $S_a(x)\subseteq S_b(y)$.

\begin{example}
  In this notation, noninterference~\eqref{eq:noninterference} is $\forall x\,\forall y.\,\bigl(\bigwedge_{i\in I} i_x=i_y\bigr)\to o_x=o_y$, and sentence~\eqref{eq:strict} is $\forall x\,\exists y.\;a_x\subsetneq a_y$. Noninference~\cite{ClarksonFKMRS14} is the policy that an observer cannot tell whether a secret input $h$ ever occurred. It is expressed by $\forall x\,\exists y.\,\bigl(\bigwedge_{i\in I} i_x=i_y\bigr)\land o_x=o_y\land h_y=\emptyset$. Generalized noninterference is expressed by $\forall x\,\forall y\,\exists z.\;h_z=h_x\land\bigl(\bigwedge_{i\in I} i_z=i_y\bigr)\land o_z=o_y$. It has the prefix of the sentences in Theorem~\ref{thm:intro}.
\end{example}

A model of a depth-one sentence is thus a family of sets, and the sentence states how these sets contain each other. A set of sets is a \emph{chain} if of any two of its elements, one contains the other. For example, the sets $\{1,\dots,v\}$ for $v\in\nat$ form a chain.

\subsection{Finite-state systems and closed sets}

\begin{definition}[Systems]
  A \emph{system} $\K$ consists of a set of states, a nonempty finite set of initial states, and for every state $s$ a letter $\lambda(s)$ and a nonempty finite set of successor states. A \emph{run} is an infinite sequence $s_0s_1s_2\cdots$ of states such that $s_0$ is initial and each $s_{j+1}$ is a successor of~$s_j$. Its trace is $\lambda(s_0)\lambda(s_1)\lambda(s_2)\cdots$. We write $T(\K)$ for the set of traces of all runs of~$\K$. A system is \emph{finite-state} if it has finitely many states.
\end{definition}

Finite-state systems are also known as Kripke structures. A system may have infinitely many states, but it is always finitely branching.

\begin{definition}[Closed sets]
  \label{def:closed}
  A set $T$ of traces is \emph{closed} if it contains every trace $t$ with the following property. For every $m\in\nat$, some trace in $T$ agrees with $t$ on the first $m$ positions.
\end{definition}

Every finite set $T$ of traces is closed. If for every $m$ some trace in $T$ agrees with $t$ on the first $m$ positions, then one trace in $T$ does this for infinitely many~$m$, and this trace is equal to~$t$. Closed sets are the closed sets of the usual topology on infinite sequences, and they are also known as limit-closed sets~\cite{EmersonH86} and as safety properties~\cite{AlpernS85}.

\begin{example}
  \label{ex:closed}
  Let $T$ be the set of all traces over $\AP=\{a\}$ on which $a$ holds exactly on a finite prefix, and let $t$ be the trace on which $a$ holds at every position. The set $T$ is not closed, because for every $m$, some trace in $T$ agrees with $t$ on the first $m$ positions, but $t\notin T$. The set $T\cup\{t\}$ is closed, and it is the set of traces of a finite-state system with two states. Both states are initial. In the first state, $a$ holds, and its successors are both states. In the second state, $a$ does not hold, and it is its own successor.
\end{example}

Closed sets are exactly the sets of traces of systems~\cite{FortinKTZ25}.

\begin{lemma}
  \label{lem:konig}
  A set of traces is closed if and only if it is equal to $T(\K)$ for some system~$\K$.
\end{lemma}

\begin{proof}
  Suppose that every finite prefix of a trace $t$ is a prefix of some trace in $T(\K)$. Consider the finite sequences of states that start in an initial state, follow the transitions, and are labeled by a prefix of~$t$. They form an infinite forest that has finitely many roots and is finitely branching. By K\H{o}nig's lemma, the forest has an infinite branch. This branch is a run of $\K$ with trace~$t$. Therefore $T(\K)$ is closed.

  Conversely, let $T$ be closed. We define a system whose states are the nonempty finite prefixes of traces in~$T$. The initial states are the prefixes of length one, the successors of a prefix are its extensions by one letter, and each prefix is labeled by its last letter. A trace belongs to this system if and only if all its prefixes are prefixes of traces in~$T$. Because $T$ is closed, the traces of the system are the traces in~$T$.
\end{proof}

\begin{definition}[Classes of models]
  A model $T$ of a sentence is a \emph{finite model} if $T$ is a finite set, a \emph{finite-state model} if $T=T(\K)$ for a finite-state system~$\K$, and a \emph{closed model} if $T$ is closed. A sentence is \emph{finitely satisfiable} if it has a finite model, and \emph{finite-state satisfiable} if it has a finite-state model.
\end{definition}

By \cref{lem:konig}, finite-state models are closed. A finite set of ultimately periodic traces is the set of traces of a finite-state system, which has one branch for each trace, and the branch ends in a cycle. If a depth-one sentence has a finite model, then it has a finite model in which all traces are ultimately periodic~\cite{MascleZ20}. By \cref{lem:columns}, it suffices to keep position~$0$ and one position for each column of the model, and to repeat the last of these positions forever. Hence every finitely satisfiable sentence is finite-state satisfiable. Systems are sometimes required to have a single initial state. The finite-state systems that we construct for Theorem~\ref{thm:intro} have one initial state, and the theorem therefore also holds under this convention.

\subsection{Two-counter machines}

\begin{definition}[Two-counter machines]
  A \emph{two-counter machine} $\M$ has a finite set of states, which includes an initial state $q_0$ and a halting state~$q_h$. Every state except $q_h$ carries one of the following instructions, where $i\in\{1,2\}$ is the number of a counter.
  \begin{itemize}
    \item $\inc(i,q)$: add one to counter $i$ and go to state $q$.
    \item $\dec(i,q,q')$: if counter $i$ is zero, go to state $q$. Otherwise, subtract one from counter~$i$ and go to state~$q'$.
  \end{itemize}
  A \emph{configuration} $(q,v_1,v_2)$ consists of a state and the values of the two counters. The \emph{run} of $\M$ is the sequence of configurations that starts in $(q_0,0,0)$ and follows the instructions. The machine \emph{halts} if its run reaches~$q_h$.
\end{definition}

It is $\Sigma^0_1$-complete whether a given two-counter machine halts, because two-counter machines can simulate Turing machines~\cite{Minsky67}.
 \section{Chains of sets}
\label{sec:limits}

A sentence that describes a machine with counters must count. This section answers two questions about counting with sets, and machines do not occur in it. How does a depth-one sentence add one to a number? The Rank Lemma gives the answer, and it holds in all sets of traces. Can a model contain infinitely many different numbers? The Gap Lemma states that a closed set of traces cannot if every trace in it has a gap.

\subsection{The Rank Lemma}

A sentence cannot fix the sets in its models. For example, no depth-one sentence distinguishes the chain $\emptyset\subsetneq\{1\}\subsetneq\{1,2\}$ from the chain $\emptyset\subsetneq\{5\}\subsetneq\{2,5\}$, because a permutation of the positions turns one into the other. In both chains, the last set has two smaller sets. A set in a chain therefore represents a number by its rank, which is the number of smaller sets in the chain~\cite{MascleZ20}. To add one to a rank, a sentence must refer to a set that comes right after a given set of the chain. A second proposition~$n$, which stands for ``next'', marks such a set on each trace. The formula
\begin{equation}
  \label{eq:gap}
  \gap(x,y)\;:=\;\; c_x\subsetneq n_x \;\land\; (\,c_y\subseteq c_x \,\lor\, n_x\subseteq c_y\,)
\end{equation}
states that the $c$-set of $x$ is a proper subset of the $n$-set of~$x$ and that the $c$-set of $y$ is contained in the $c$-set of $x$ or contains the $n$-set of~$x$. The \emph{gap} of a trace $x$ is the set $S_n(x)\setminus S_c(x)$.

Let $T$ be a set of traces such that $\gap(x,y)$ is true for all $x,y\in T$. Then every trace in $T$ has a nonempty gap. The $c$-sets of the traces in $T$ form a chain, because for all $x,y\in T$, the $c$-set of $y$ is contained in the $c$-set of $x$ or contains the $n$-set of~$x$, which contains the $c$-set of~$x$. The \emph{rank} of a trace $x\in T$ is the number of $c$-sets of traces in $T$ that are proper subsets of the $c$-set of~$x$. The rank may be infinite, and $\infty+1=\infty$. If the $c$-set of $x$ is empty, the rank is~$0$.

\begin{lemma}[Rank Lemma]
  \label{lem:rank}
  Let $T$ be a set of traces such that $\gap(x,y)$ is true for all $x,y\in T$, and let $x$ and $z$ be traces in $T$ such that the $c$-set of $z$ is equal to the $n$-set of~$x$. Then the rank of $z$ is the rank of $x$ plus one.
\end{lemma}

\begin{proof}
  The $c$-set of a trace $y\in T$ is a proper subset of $S_c(z)=S_n(x)$ if and only if it is a subset of $S_c(x)$. One direction holds because $S_c(x)$ is a proper subset of $S_n(x)$. For the other direction, let $S_c(y)$ be a proper subset of $S_n(x)$. Then $S_c(y)$ does not contain $S_n(x)$, and $\gap(x,y)$ yields $S_c(y)\subseteq S_c(x)$. The $c$-sets that are proper subsets of the $c$-set of $z$ are therefore the proper subsets of the $c$-set of $x$ and the $c$-set of $x$ itself.
\end{proof}

A chain with ranks can represent every natural number. Nothing in the formula $\gap$ prevents an infinite chain, in which ranks can be infinite. A closed set of traces does prevent it.

\subsection{Limits}

An infinite chain yields an infinite sequence of traces. A closed set contains a limit of every sequence of its traces.

\begin{lemma}[Limit Lemma]
  \label{lem:limit}
  Let $x_0,x_1,x_2,\dots$ be traces in a closed set~$T$. Then $T$ contains a trace $s$ such that every finite prefix of $s$ is a prefix of $x_m$ for infinitely many~$m$. If $S_a(x_0)\subseteq S_a(x_1)\subseteq S_a(x_2)\subseteq\cdots$ for a proposition~$a$, then $S_a(s)$ is the union of the sets $S_a(x_m)$.
\end{lemma}

\begin{proof}
  We construct $s$ letter by letter. There are finitely many letters. One can therefore choose finite words $w_0,w_1,w_2,\dots$ such that $w_l$ has length~$l$, $w_{l+1}$ extends $w_l$, and $w_l$ is a prefix of $x_m$ for infinitely many~$m$. Let $s$ be the trace with the prefixes~$w_l$. Because $T$ is closed, $T$ contains~$s$.

  Suppose that the $a$-sets increase, and let $j$ be a position. For infinitely many~$m$, the trace $x_m$ has the same letter as $s$ at position~$j$. If $j\in S_a(s)$, then $j\in S_a(x_m)$ for these traces~$x_m$. Conversely, if $j\in S_a(x_m)$ for some~$m$, then $j$ also belongs to the $a$-sets of all later traces in the sequence. One of the later traces has the same letter as $s$ at position~$j$, and therefore $j\in S_a(s)$.
\end{proof}

We call a trace $s$ with the property in the lemma a \emph{limit} of the sequence. Limits bound the positions at which something happens for the first time. In the set $T$ of \cref{ex:closed}, which is not closed, $\lnot a$ holds at some position of every trace, but the first such position can be arbitrarily large. A closed set does not permit this.

\begin{lemma}[Bound Lemma]
  \label{lem:bound}
  Let $T$ be a closed set of traces, and let $\beta$ be a Boolean combination of propositions that holds at some position of every trace in~$T$. Then there is a number $N$ such that $\beta$ holds at a position smaller than $N$ on every trace in~$T$.
\end{lemma}

\begin{proof}
  Suppose that there is no such number. Then for every $m$, there is a trace $x_m\in T$ on which $\beta$ holds at no position smaller than~$m$. Let $s\in T$ be a limit of the sequence $x_0,x_1,x_2,\dots$, and let $j$ be a position. Some trace $x_m$ with $m>j$ has the same letter as $s$ at position~$j$, and $\beta$ does not hold at this position of~$x_m$. Hence $\beta$ holds at no position of~$s$, which contradicts the assumption.
\end{proof}

\subsection{The Gap Lemma}

Suppose that $\gap(x,y)$ is true for all traces of a closed set, and that the $c$-sets of the traces $x_0,x_1,x_2,\dots$ strictly increase, as in \cref{fig:limit}. The gap of each trace is contained in the $c$-sets of all later traces. The gaps are therefore disjoint, and every position lies in the gap of at most one of these traces. A limit of the sequence then has an empty gap, which the formula excludes. The general case also covers chains that are not ordered like the natural numbers.

\begin{lemma}[Gap Lemma]
  \label{lem:gap}
  Let $T$ be a closed set of traces such that $\gap(x,y)$ is true for all $x,y\in T$. Then the traces in $T$ have only finitely many different $c$-sets.
\end{lemma}

\begin{proof}
  The formula $\gap(x,x)$ implies that every trace $x\in T$ has a nonempty gap. By the Bound Lemma for $\lnot c\land n$, there is a number $N$ such that the gap of every trace in $T$ contains a position smaller than~$N$.

  Traces with different $c$-sets have disjoint gaps. To prove this, let $x$ and $y$ be traces in $T$ with $S_c(x)\subsetneq S_c(y)$. The formula $\gap(x,y)$ yields $S_n(x)\subseteq S_c(y)$. The gap of $x$ is a subset of $S_n(x)$, and the gap of $y$ is disjoint from $S_c(y)$. The $c$-sets form a chain, and of two different $c$-sets, one is therefore a proper subset of the other. Choose one trace in $T$ for each $c$-set. The gaps of the chosen traces are disjoint, and each of them contains a position smaller than~$N$. Hence there are at most $N$ different $c$-sets.
\end{proof}

As a consequence, a depth-one sentence can force a chain to be finite in all closed sets of traces, without a bound on its length.

\begin{proposition}
  \label{prop:fin}
  For every $N\geq 1$, the sentence $\forall x\,\forall y.\,\gap(x,y)$ has a finite-state model with exactly $N$ different $c$-sets. Every closed model of this sentence has only finitely many different $c$-sets.
\end{proposition}

\begin{proof}
  For $1\leq i\leq N$, let $t_i$ be the trace with the $c$-set $\{1,\dots,i-1\}$ and the $n$-set $\{1,\dots,i\}$. The set $\{t_1,\dots,t_N\}$ is a model of the sentence. It is finite-state, because its traces are ultimately periodic. The second claim is the Gap Lemma.
\end{proof}

Over arbitrary sets of traces, no depth-one sentence has this property (\cref{cor:finiteness}).
 \section{Finite-state systems}
\label{sec:main}

Is it decidable whether a depth-one sentence has a finite-state model? By the Gap Lemma, a chain with gaps is finite in every closed set of traces, and finite-state models are closed. In this section, we use such chains as the counters of a two-counter machine. The sentence for a machine describes its run, and a closed set of traces can contain the run only if the run ends.

\begin{theorem}
  \label{thm:main}
  For every two-counter machine $\M$ one can compute in polynomial time a depth-one sentence $\varphi_\M$ of the form $\forall x\,\forall y\,\exists z.\,\psi$ with the following properties.
  \begin{enumerate}[(a)]
    \item If $\M$ halts, then $\varphi_\M$ has a finite-state model with finitely many traces.
    \item If $\varphi_\M$ has a closed model, then $\M$ halts.
    \item The sentence $\varphi_\M$ has a model.
  \end{enumerate}
\end{theorem}

Finite models and finite-state models are closed. The theorem therefore implies that $\varphi_\M$ has a finite model if and only if $\M$ halts, and the same holds for finite-state models and for closed models. Together with part~(c), this proves Theorem~\ref{thm:intro}. For parts (a) and~(c), we write down the run of $\M$ as a set of traces. Part~(b) requires limits.

\subsection{The reduction}
\label{sec:sentence}

Let $\M$ be a two-counter machine. In the model that we construct from the run of $\M$, each trace represents a configuration and the number of steps after which $\M$ reaches it. For example, suppose that $\M$ is in the configuration $(q,2,0)$ after three steps. The trace for this configuration has the sets $\{1,2\}$ and $\{1,2,3\}$ for the first counter, the sets $\emptyset$ and $\{1\}$ for the second counter, and the sets $\{1,2,3\}$ and $\{1,2,3,4\}$ for the number of steps. In each pair, the first set represents a value, and the second set is the next set of the chain. If the instruction of $q$ adds one to the first counter, then the first counter of the next trace has the set $\{1,2,3\}$. The sentence $\varphi_\M$ uses the following propositions.
\begin{itemize}
  \item Every state $q$ of $\M$ is a proposition. A trace $x$ \emph{is in state} $q$ if $q_x\neq\emptyset$.
  \item For $i\in\{1,2,3\}$, there are propositions $c^i$ and~$n^i$, and $\gap_i$ is the formula~\eqref{eq:gap} for them. For $i\in\{1,2\}$, the $c^i$-set of a trace represents the value of counter~$i$. The $c^3$-set represents a \emph{clock}, which is a third counter that increases by one with every step of~$\M$.
\end{itemize}
\Cref{tab:formulas} lists the formulas from which $\varphi_\M$ is built.

\begin{table}
  \caption{The formulas in $\varphi_\M$, for $i\in\{1,2,3\}$. The disjunction ranges over all states $q\neq q_h$.}
  \label{tab:formulas}
  \centering
  \begin{tabular}{lll}
    \toprule
    Formula & Definition & Meaning \\
    \midrule
    $\gap_i(x,y)$ & $c^i_x\subsetneq n^i_x\land(c^i_y\subseteq c^i_x\lor n^i_x\subseteq c^i_y)$ & The formula~\eqref{eq:gap} for $c^i$ and $n^i$\\[2pt]
    $\one(x)$ & $q_x\neq\emptyset$ for exactly one state $q$ & The trace $x$ is in exactly one state\\[2pt]
    $\init(z)$ & $z$ is in state $q_0\land c^1_z=\emptyset\land c^2_z=\emptyset$ & The trace $z$ represents the initial configuration\\[2pt]
    $\move(x,z)$ & $\bigvee_{q}\bigl(x\text{ is in state }q\land\exec_q(x,z)\bigr)$ & The trace $z$ results from $x$ by an instruction\\[2pt]
    $\step(x,z)$ & $\move(x,z)\land c^3_z=n^3_x$ & The same, and the clock increases by one\\
    \bottomrule
  \end{tabular}
\end{table}
 
The formula $\exec_q(x,z)$ states that $z$ results from $x$ by the instruction of the state~$q$. An increment makes the $n$-set of $x$ the $c$-set of~$z$. A decrement is an increment read backwards, and the test for zero asks whether the $c$-set is empty. Let $j$ denote the counter other than~$i$. If the instruction is $\inc(i,q')$, then
\[
  \exec_q(x,z)\;:=\;\; z\text{ is in state }q'\;\land\; c^i_z=n^i_x\;\land\; c^j_z=c^j_x .
\]
If the instruction is $\dec(i,q',q'')$, then $\exec_q(x,z)$ is the disjunction of the formulas
\begin{align*}
  & z\text{ is in state }q'\;\land\; c^i_x=\emptyset\;\land\; c^i_z=\emptyset\;\land\; c^j_z=c^j_x \qquad\text{and}\\
  & z\text{ is in state }q''\;\land\; n^i_z=c^i_x\;\land\; c^j_z=c^j_x .
\end{align*}
The first formula covers the case that counter $i$ is zero, and the second formula covers the case that it is positive. The sentence $\varphi_\M$ is
\begin{align*}
  \varphi_\M\;:=\;\;\forall x\,\forall y\,\exists z.\;\; & \gap_1(x,y)\,\land\,\gap_2(x,y)\,\land\,\gap_3(x,y)\,\land\,\one(x)\\
  &\land\;\bigl(\,\step(x,z)\;\lor\;(x\text{ is in state }q_h\,\land\,\init(z))\,\bigr).
\end{align*}
The first line compares $x$ with every trace $y$ of the model. It requires that the two counters and the clock form chains with gaps and that $x$ is in exactly one state. The second line serves two purposes with one existential quantifier. A trace outside of $q_h$ must have a successor. A trace in $q_h$ needs no successor, and its variable $z$ is used to require that the model contains a trace for the initial configuration. The clock is necessary for machines that run forever through finitely many configurations. For example, if a machine stays in the configuration $(q_0,0,0)$ forever, then without the clock, a single trace for this configuration would be its own successor and would form a finite model. The body of $\varphi_\M$ is a Boolean combination of formulas $\F\beta$, and $\varphi_\M$ can be computed in polynomial time.

\subsection{Proof of parts (a) and (c)}

\begin{proof}[Proof of \cref{thm:main}, parts (a) and (c)]
  The run of $\M$ yields a model with one trace for each step. A configuration that the run reaches several times has several traces, which differ in the clock. Let $(q,v_1,v_2)$ be the configuration after $m$ steps. The trace $t_m$ has the following sets, for $i\in\{1,2\}$:
  \begin{align*}
    S_q(t_m)&=\{1\}, & S_{c^i}(t_m)&=\{1,\dots,v_i\}, & S_{n^i}(t_m)&=\{1,\dots,v_i+1\},\\
    &&S_{c^3}(t_m)&=\{1,\dots,m\}, & S_{n^3}(t_m)&=\{1,\dots,m+1\}.
  \end{align*}
  All other propositions do not occur on~$t_m$. Let $T$ be the set of all these traces. If $\M$ halts after $N$ steps, then $T=\{t_0,\dots,t_N\}$. Otherwise, $T$ is infinite.

  The set $T$ is a model of $\varphi_\M$ in both cases. The sets $\{1,\dots,v\}$ are ordered by inclusion like the numbers~$v$, and no such set lies strictly between $\{1,\dots,v\}$ and $\{1,\dots,v+1\}$. Therefore $\gap_1$, $\gap_2$, and $\gap_3$ are true for all pairs of traces in~$T$, and $\one$ is true for all traces in~$T$. If the run continues after step~$m$, then $\step(t_m,t_{m+1})$ is true. For example, if the machine subtracts one from counter~$i$, then the $n^i$-set of $t_{m+1}$ is $\{1,\dots,(v_i-1)+1\}$, which is the $c^i$-set of~$t_m$. If the run ends with $t_m$, then $t_m$ is in state $q_h$, and $\init(t_0)$ is true. This proves~(c).

  If $\M$ halts, then $T$ is finite. All traces in $T$ start with the empty letter and have only empty letters from some position on. A finite-state system with the set of traces $T$ has an initial state with the empty letter and one branch for each trace in~$T$. Each branch ends in a state that has the empty letter and is its own successor. This proves~(a).
\end{proof}

\subsection{Proof of part (b)}

For part~(b), we must find the run of $\M$ in an arbitrary closed model of~$\varphi_\M$. The traces in such a model can differ from the traces $t_m$ above, and the model can contain traces that are unrelated to the run. We recover the values of the counters from the chains in the model. In this subsection, $T$ is a set of traces such that $\gap_1(x,y)$, $\gap_2(x,y)$, and $\one(x)$ are true for all $x,y\in T$. Every model of $\varphi_\M$ has this property.

The \emph{rank} of a trace $x\in T$ for counter~$i$ is its rank in the chain of the $c^i$-sets of the traces in~$T$. A trace $x\in T$ \emph{represents} the configuration $(q,v_1,v_2)$ if $x$ is in state $q$ and its ranks for the two counters are $v_1$ and~$v_2$.

\begin{lemma}[Simulation Lemma]
  \label{lem:simulation}
  Let $x\in T$ represent a configuration of $\M$, and let $z\in T$ be a trace such that $\move(x,z)$ is true. Then the state of $x$ is not~$q_h$, and $z$ represents the next configuration of~$\M$.
\end{lemma}

\begin{proof}
  Let $(q,v_1,v_2)$ be the configuration that $x$ represents. Because $x$ is in exactly one state, $\move(x,z)$ implies that $q\neq q_h$ and that $\exec_q(x,z)$ is true. Let $i$ be the counter in the instruction of~$q$. The traces $x$ and $z$ have the same $c^j$-set for the other counter~$j$, and hence the same rank.

  If the instruction is $\inc(i,q')$, then $z$ is in state $q'$, and its rank for counter~$i$ is $v_i+1$ by the Rank Lemma. Suppose that the instruction is $\dec(i,q',q'')$. If the first disjunct of $\exec_q(x,z)$ is true, then the $c^i$-sets of $x$ and $z$ are empty. In this case $v_i=0$, the machine goes to state $q'$ and leaves the counters unchanged, and $z$ is in state $q'$ with rank~$0$ for counter~$i$. If the second disjunct is true, then the $n^i$-set of $z$ is the $c^i$-set of~$x$. By the Rank Lemma, $v_i$ is the rank of $z$ plus one. In this case $v_i>0$, the machine subtracts one and goes to state~$q''$, and $z$ is in state $q''$ with rank $v_i-1$ for counter~$i$.
\end{proof}

\begin{proof}[Proof of \cref{thm:main}, part (b)]
  Let $T$ be a closed model of~$\varphi_\M$. A \emph{path} is a finite or infinite sequence $x_0,x_1,x_2,\dots$ of traces in $T$ such that $\step(x_m,x_{m+1})$ is true for all neighbors in the sequence. The $c^3$-sets strictly increase along a path, because $\step(x,z)$ implies that the $c^3$-set of $x$ is a proper subset of its $n^3$-set, which is the $c^3$-set of~$z$. Moreover, $\gap_3(x,y)$ is true for all $x,y\in T$. By the Gap Lemma, $T$ has only finitely many different $c^3$-sets. Hence no path is infinite.

  The model contains a trace for the initial configuration. To find it, we choose a path that starts in any trace of $T$ and cannot be extended. Let $x$ be its last trace. Because $\step(x,z)$ is false for all $z\in T$, the second line of $\varphi_\M$ implies that $x$ is in state $q_h$ and that $\init(r_0)$ is true for some trace $r_0\in T$.

  Let $r_0,r_1,\dots,r_N$ be a path that starts in $r_0$ and cannot be extended. The trace $r_0$ represents the initial configuration of~$\M$. By the Simulation Lemma, $r_m$ represents the configuration of $\M$ after $m$ steps, for all $m\leq N$. As above, the last trace $r_N$ is in state~$q_h$. The run of $\M$ therefore reaches $q_h$ after $N$ steps.
\end{proof}

\subsection{Complexity}

\begin{corollary}
  \label{cor:complete}
  It is $\Sigma^0_1$-complete, and hence undecidable, whether a depth-one sentence has a finite-state model. The same holds for finite models. Hardness holds even for satisfiable sentences of the form $\forall x\,\forall y\,\exists z.\,\psi$.
\end{corollary}

\begin{proof}
  Hardness follows from \cref{thm:main}. For membership, it is decidable whether $T(\K)\models\varphi$ for a finite-state system $\K$ and a HyperLTL sentence $\varphi$~\cite{ClarksonFKMRS14,FinkbeinerRS15}, and one can enumerate all finite-state systems. For finite models, it is decidable whether a sentence has a model with at most $N$ traces~\cite{MascleZ20}, and one can enumerate all numbers~$N$.
\end{proof}

The hardness does not come from satisfiability, because every sentence $\varphi_\M$ has a model. No algorithm can decide whether some finite-state system is among the models. The sentences $\varphi_\M$ have three variables, but the number of their propositions grows with~$\M$. This is unavoidable. For a fixed quantifier prefix and a fixed set of propositions, there are only finitely many depth-one sentences up to equivalence, and each of them either has a finite-state model or has none.
 \section{Closed sets of traces}
\label{sec:closed}

In \cref{sec:main}, every trace must have a gap, and limits make all chains finite. What can a depth-one sentence express in closed sets if only some traces must have a gap, and a chain can be infinite? In this section, we prove that it can express second-order arithmetic.

The formulas of \emph{second-order arithmetic}~\cite{Simpson09} have variables for natural numbers and variables for sets of natural numbers, and both can be quantified. We can assume that the atomic formulas are $i=j$, $i+j=h$, $i\cdot j=h$, and $i\in A$. Every problem in the arithmetical or the analytical hierarchy is defined by a formula of second-order arithmetic~\cite[Section~1.1]{FrenkelRZ26}. By Tarski's theorem on the undefinability of truth, no formula of second-order arithmetic defines the set of its true sentences. Truth in second-order arithmetic therefore lies outside both hierarchies.

\thmclosed*

Problem (b) is a special case of~(c). To reduce (c) to~(a), we describe closed sets by trees. The finite prefixes of the traces in a closed set form a tree in which every node has a child. Conversely, the infinite branches of such a tree form a closed set. Finite words can be encoded by numbers, and trees and traces can be encoded by sets of numbers. A sentence of second-order arithmetic can therefore express that some tree exists whose branches satisfy a given HyperLTL sentence. Quantifiers over traces become quantifiers over sets that encode branches, and the quantifier-free part of the HyperLTL sentence becomes a first-order formula about positions.

The remaining part of this section reduces (a) to~(b). We construct a depth-one sentence $\Omega$ such that every closed model of $\Omega$ contains a copy of the natural numbers with addition and multiplication, as well as a trace for every set of natural numbers. Limits serve two purposes in this construction. They exclude nonstandard numbers (\cref{lem:standard}), and they produce infinite sets of numbers from finite ones (\cref{lem:sets}).

\subsection{The standard model}

\begin{table}
  \caption{The traces in $T_\nat$, for all $i,j\in\nat$.}
  \label{tab:standard}
  \centering
  \begin{tabular}{ll}
    \toprule
    Number $i$ & $c=[i]$,\; $n=[i+1]$,\; $e=\{i\}$\\
    Table entry for $i$ and $j$ & $c=\nat$,\; $g=\{\langle i,j\rangle\}$,\; $u=[i]$,\; $v=[j]$,\; $\oplus=[i+j]$,\; $\otimes=[i\cdot j]$\\
    All other traces & $c=\nat$,\; $e=\emptyset$,\; $g=\emptyset$,\; and arbitrary sets for the other propositions\\
    \bottomrule
  \end{tabular}
\end{table}
 
\Cref{tab:standard} defines a set $T_\nat$ of traces, which is the standard model of~$\Omega$. It contains all traces that have one of the listed forms. In the table, $[i]$ is the set $\{0,1,\dots,i-1\}$, and $\langle i,j\rangle$ is a number that encodes the pair of $i$ and~$j$. In the first two rows, all sets that are not listed are empty. Position~$0$ plays no special role in this section, because all atoms in the axioms are in the scope of temporal operators. The set $T_\nat$ contains traces of three kinds.
\begin{itemize}
  \item For every $i\in\nat$, one trace represents the number~$i$. Its $c$-set represents the value and its $n$-set is the next larger set, as for the counters of~$\varphi_\M$. The $e$-set consists of a position that belongs to no other number.
  \item For all $i,j\in\nat$, one trace is an entry in the tables of addition and multiplication. The propositions $u,v,\oplus,\otimes$ represent the numbers $i$, $j$, $i+j$, and $i\cdot j$, and the proposition $g$ marks the trace as a table entry.
  \item All other traces represent sets of natural numbers. The $d$-set of such a trace is the set that it represents.
\end{itemize}
The sentence $\Omega$ is the conjunction of twelve axioms for numbers, sets, and tables. A conjunction of depth-one sentences is equivalent to a depth-one sentence.

\subsection{Numbers}

A trace $x$ \emph{is a number} if $e_x\neq\emptyset$, and $\num(x)$ denotes this formula. The axioms are
\begin{align}
  &\exists x.\;\num(x)\land c_x=\emptyset, \tag{N1}\label{ax:n1}\\
  &\forall x\,\exists y.\;\num(x)\to \num(y)\land c_y=n_x, \tag{N2}\label{ax:n2}\\
  &\forall x\,\exists y.\;\num(x)\to c_x=\emptyset\lor(\num(y)\land n_y=c_x), \tag{N3}\label{ax:n3}\\
  &\forall x\,\forall y.\;\num(x)\land\num(y)\to \gap(x,y), \tag{N4}\label{ax:n4}\\
  &\forall x\,\forall y.\;\num(x)\land\lnot\num(y)\to c_x\subseteq c_y. \tag{N5}\label{ax:n5}
\end{align}
Axiom \eqref{ax:n1} states that some number has an empty $c$-set. By \eqref{ax:n2} and~\eqref{ax:n3}, every number has a next number, and every number with a nonempty $c$-set has a previous number. Axiom~\eqref{ax:n4} requires the formula~\eqref{eq:gap} for all pairs of numbers, and the $c$-sets of the numbers therefore form a chain. Axiom~\eqref{ax:n5} places all other traces above all numbers. The Gap Lemma does not make the chain of numbers finite, because \eqref{ax:n4} applies only to numbers, and a limit of numbers need not be a number. Over arbitrary sets of traces, compactness yields models of these axioms with nonstandard numbers, which are larger than $0,1,2,\dots$. In a closed model, the number of~\eqref{ax:n1} and its successors by~\eqref{ax:n2} have a limit. By \eqref{ax:n3} and~\eqref{ax:n4}, this limit is not a number, and by~\eqref{ax:n5}, all numbers lie below it. No room is then left for a nonstandard number.

\begin{lemma}
  \label{lem:standard}
  Let $T$ be a closed model of \eqref{ax:n1} to~\eqref{ax:n5}. There are numbers $r_0,r_1,r_2,\dots$ in $T$ such that the $c$-set of $r_0$ is empty, the $c$-set of $r_{i+1}$ is the $n$-set of~$r_i$, and the $c$-set of every number in $T$ is equal to the $c$-set of exactly one~$r_i$.
\end{lemma}

\begin{proof}
  Let $r_0$ be a number as in~\eqref{ax:n1}, and let $r_{i+1}$ result from $r_i$ by~\eqref{ax:n2}. By~\eqref{ax:n4}, the $c$-sets of $r_0,r_1,r_2,\dots$ strictly increase. Let $U$ be their union. By the Limit Lemma, $T$ contains a trace $s$ with $S_c(s)=U$.

  No number has the $c$-set~$U$. Suppose that $x$ is a number with $S_c(x)=U$. Since $U$ is nonempty, \eqref{ax:n3} yields a number $y$ with $S_n(y)=U$. By~\eqref{ax:n4}, $S_c(y)$ is a proper subset of $S_n(y)=U$. Because $U$ is the union of the sets $S_c(r_i)$, some $S_c(r_i)$ is not contained in $S_c(y)$. Axiom \eqref{ax:n4} for $y$ and~$r_i$ then yields $S_n(y)\subseteq S_c(r_i)$. However, $S_n(y)=U$ contains $S_c(r_{i+1})$, which is strictly larger than $S_c(r_i)$.

  In particular, $s$ is not a number. Let $y$ be a number in~$T$. By~\eqref{ax:n5}, $S_c(y)\subseteq S_c(s)=U$, and the inclusion is strict because no number has the $c$-set~$U$. Let $i$ be the smallest index such that $S_c(r_i)$ is not contained in $S_c(y)$. Then $i>0$ and $S_c(r_{i-1})\subseteq S_c(y)$, because $S_c(r_0)$ is empty. Since $S_n(r_{i-1})=S_c(r_i)$ is not contained in $S_c(y)$, axiom \eqref{ax:n4} for $r_{i-1}$ and~$y$ yields $S_c(y)\subseteq S_c(r_{i-1})$. Hence $S_c(y)=S_c(r_{i-1})$.
\end{proof}

For each closed model, we fix numbers $r_0,r_1,r_2,\dots$ as in the lemma. A number $x\in T$ \emph{has the value} $i$ if $S_c(x)=S_c(r_i)$. Every number has exactly one value, and every natural number is the value of some number in~$T$. The axiom
\begin{align}
  &\forall x\,\forall y.\;\num(x)\land\num(y)\to (c_x=c_y\land e_x=e_y)\lor\bigl(c_x\neq c_y\land\G\lnot(e_x\land e_y)\bigr) \tag{N6}\label{ax:n6}
\end{align}
requires that numbers with the same value have the same $e$-set and that numbers with different values have disjoint $e$-sets.

\subsection{Sets}

A trace $x$ \emph{denotes} the set of all values of numbers $y$ such that $S_e(y)$ and $S_d(x)$ have a common position. The formula $\F(e_y\land d_x)$ expresses this condition. Every trace thus denotes a set of natural numbers. The axioms
\begin{align}
  &\exists x.\;d_x=\emptyset, \tag{S1}\label{ax:s1}\\
  &\forall x\,\forall y\,\exists z.\;\num(y)\to\G\bigl(d_z\leftrightarrow(d_x\lor e_y)\bigr) \tag{S2}\label{ax:s2}
\end{align}
require that some trace denotes the empty set, and that for every set $A$ denoted by a trace and every number with value~$i$, some trace denotes $A\cup\{i\}$. All finite sets are therefore denoted by traces. Limits yield the infinite sets. For example, if traces with increasing $d$-sets denote the sets $\{0\}$, $\{0,2\}$, $\{0,2,4\}$, and so on, then a limit of these traces denotes the set of all even numbers.

\begin{lemma}
  \label{lem:sets}
  Let $T$ be a closed model of the axioms \eqref{ax:n1} to \eqref{ax:n6}, \eqref{ax:s1}, and~\eqref{ax:s2}. Every set $A$ of natural numbers is denoted by some trace in~$T$.
\end{lemma}

\begin{proof}
  For $l\in\nat$, let $E_l$ be the union of the sets $S_e(r_i)$ over all $i\in A$ with $i<l$. By~\eqref{ax:s1}, \eqref{ax:s2}, and induction on~$l$, some trace $x_l\in T$ has the $d$-set~$E_l$. Since $E_0\subseteq E_1\subseteq E_2\subseteq\cdots$, the Limit Lemma yields a trace $x\in T$ whose $d$-set is the union of all sets~$E_l$. This union is the union of the sets $S_e(r_i)$ over all $i\in A$. By~\eqref{ax:n6}, a set $S_e(r_h)$ has a common position with it if and only if $h\in A$. Hence $x$ denotes~$A$.
\end{proof}

\subsection{Addition and multiplication}

A trace $f$ is a \emph{table entry} if $g_f\neq\emptyset$, and $\tab(f)$ denotes this formula. It is a \emph{table entry for $i$ and $j$} if its $u$-set and its $v$-set are the $c$-sets of $r_i$ and~$r_j$. The following axioms ensure that its $\oplus$-set and its $\otimes$-set are the $c$-sets of $r_{i+j}$ and~$r_{i\cdot j}$.
\begin{align}
  &\forall x\,\forall y\,\exists f.\;\num(x)\land\num(y)\to\tab(f)\land u_f=c_x\land v_f=c_y, \tag{T1}\label{ax:t1}\\
  &\forall f.\;\tab(f)\land v_f=\emptyset\to\oplus_f=u_f\land\otimes_f=\emptyset, \tag{T2}\label{ax:t2}\\
  &\forall f\,\forall f'\,\forall y\,\forall z.\;\suc(f,f',y)\land\num(z)\land\oplus_f=c_z \to\oplus_{f'}=n_z, \tag{T3}\label{ax:t3}\\
  &\forall f\,\forall f'\,\forall y\,\exists z.\;\suc(f,f',y)\to \tab(z)\land u_z=\otimes_f\land v_z=u_f\land\oplus_z=\otimes_{f'}. \tag{T4}\label{ax:t4}
\end{align}
The formula $\suc(f,f',y)$ is $\tab(f)\land\tab(f')\land\num(y)\land u_f=u_{f'}\land v_f=c_y\land v_{f'}=n_y$. It states that $f$ and $f'$ are table entries with the same first argument and that the second argument of $f'$ comes right after the second argument of~$f$. The axioms (T2) to~(T4) correspond to the equations
\[
  i+0=i,\qquad i\cdot 0=0,\qquad i+(j+1)=(i+j)+1,\qquad i\cdot(j+1)=i\cdot j+i.
\]

\begin{lemma}
  \label{lem:tables}
  Let $T$ be a closed model of all twelve axioms, and let $f\in T$ be a table entry for $i$ and~$j$. Then its $\oplus$-set and its $\otimes$-set are the $c$-sets of $r_{i+j}$ and~$r_{i\cdot j}$.
\end{lemma}

\begin{proof}
  The proof is by induction on~$j$, first for $\oplus$ and then for~$\otimes$. For $j=0$, both claims follow from~\eqref{ax:t2}. For the step from $j$ to $j+1$, let $f'$ be a table entry for $i$ and $j+1$. By~\eqref{ax:t1}, there is a table entry $f$ for $i$ and~$j$, and the claim holds for~$f$ by induction. The formula $\suc(f,f',r_j)$ is true. For $\oplus$, axiom~\eqref{ax:t3} with $z=r_{i+j}$ implies that the $\oplus$-set of $f'$ is the $n$-set of $r_{i+j}$, which is the $c$-set of $r_{i+j+1}$. For $\otimes$, the trace $z$ in~\eqref{ax:t4} is a table entry for $i\cdot j$ and~$i$. Its $\oplus$-set is the $c$-set of $r_{i\cdot j+i}$, and it is also the $\otimes$-set of~$f'$.
\end{proof}

\subsection{Reduction}

We translate a sentence $\Phi$ of second-order arithmetic into a depth-one sentence $\Phi^*$. Number variables and set variables become trace variables. A quantifier over numbers is restricted to traces $x$ with $\num(x)$, and a quantifier over sets ranges over all traces. The atomic formulas are translated as follows, where $x,y,z,s$ are the trace variables for $i,j,h,A$:
\begin{align*}
  i=j &\quad\text{becomes}\quad c_x=c_y, \\
  i\in A &\quad\text{becomes}\quad \F(e_x\land d_s),\\
  i+j=h &\quad\text{becomes}\quad \exists f.\;\tab(f)\land u_f=c_x\land v_f=c_y\land\oplus_f=c_z,\\
  i\cdot j=h &\quad\text{becomes}\quad \exists f.\;\tab(f)\land u_f=c_x\land v_f=c_y\land\otimes_f=c_z.
\end{align*}
Since no trace quantifier is in the scope of a temporal operator, $\Phi^*$ is equivalent to a depth-one sentence.

\begin{lemma}
  \label{lem:translation}
  Let $T$ be a closed model of~$\Omega$. Then $T\models\Phi^*$ if and only if $\Phi$ is true.
\end{lemma}

\begin{proof}
  By \cref{lem:standard,lem:sets}, the values of the numbers in $T$ are exactly the natural numbers, and the sets denoted by the traces in $T$ are exactly the sets of natural numbers. The quantifiers of $\Phi^*$ therefore range over the intended objects. The formulas for $i=j$ and $i\in A$ have the intended meaning by definition and by~\eqref{ax:n6}. The formulas for $i+j=h$ and $i\cdot j=h$ have the intended meaning by~\cref{lem:tables}, because a table entry for $i$ and $j$ exists by~\eqref{ax:t1}.
\end{proof}

\begin{lemma}
  \label{lem:stdmodel}
  The set $T_\nat$ is a closed model of~$\Omega$.
\end{lemma}

\begin{proof}
  We check the axioms. In $T_\nat$, only the numbers have a nonempty $e$-set, only the table entries have a nonempty $g$-set, and $[i]=[j]$ holds only if $i=j$. Axiom~\eqref{ax:n1} holds for the number~$0$. The $c$-set of the number $i+1$ is the $n$-set of the number~$i$, which gives \eqref{ax:n2} and~\eqref{ax:n3}. For two numbers $i$ and~$j$, the set $[j]$ is contained in $[i]$ if $j\leq i$, and it contains $[i+1]$ otherwise, which gives~\eqref{ax:n4}. Every trace that is not a number has the $c$-set~$\nat$, which gives~\eqref{ax:n5}. Different numbers have different $c$-sets and disjoint $e$-sets, which gives~\eqref{ax:n6}. Axiom~\eqref{ax:s1} holds for the number~$0$, and \eqref{ax:s2} holds because every set is the $d$-set of a trace of the third kind.

  For~\eqref{ax:t1}, the $u$-set and the $v$-set of the table entry for $i$ and~$j$ are the $c$-sets of the numbers $i$ and~$j$. A table entry with an empty $v$-set is an entry for some $i$ and~$0$. Its $\oplus$-set is $[i+0]$, which is its $u$-set, and its $\otimes$-set is $[i\cdot 0]=\emptyset$, which gives~\eqref{ax:t2}. Suppose that $\suc(f,f',y)$ is true. Then $f$ is the table entry for some $i$ and~$j$, $y$ is the number~$j$, and $f'$ is the table entry for $i$ and $j+1$. For~\eqref{ax:t3}, the number with the $c$-set $[i+j]$ has the $n$-set $[i+j+1]$, which is the $\oplus$-set of~$f'$. For~\eqref{ax:t4}, the table entry for $i\cdot j$ and~$i$ has the $u$-set $[i\cdot j]$, the $v$-set $[i]$, and the $\oplus$-set $[i\cdot j+i]$, which is the $\otimes$-set $[i\cdot(j+1)]$ of~$f'$.

  To prove that $T_\nat$ is closed, let $t$ be a trace such that all its finite prefixes are prefixes of traces in~$T_\nat$. If $e$ holds at some position $i$ of $t$, then $t$ is the number with value~$i$, because no other trace in $T_\nat$ has $e$ at position~$i$. Similarly, if $g$ holds at some position of $t$, then $t$ is the table entry that belongs to this position. Suppose that neither $e$ nor $g$ occurs on~$t$, and let $j$ be a position. Some trace in $T_\nat$ agrees with $t$ on the first $j+1$ positions. If this trace is not a number, then its $c$-set is $\nat$, and $c$ holds at position~$j$. If it is the number with value~$i$, then $i>j$, because $e$ does not hold at the first $j+1$ positions of~$t$. Again, $c$ holds at position~$j$. Hence $t$ is a trace of the third kind.
\end{proof}

\begin{proof}[Proof of \cref{thm:closed}]
  It remains to reduce (a) to~(b). Given a sentence $\Phi$, we compute the depth-one sentence $\Omega\land\Phi^*$. If it has a closed model, then $\Phi$ is true by \cref{lem:translation}. If $\Phi$ is true, then $T_\nat$ is a closed model of $\Omega\land\Phi^*$ by \cref{lem:translation,lem:stdmodel}.
\end{proof}

The set $T_\nat$ does not depend on~$\Phi$. By \cref{lem:translation,lem:stdmodel}, $\Phi$ is true if and only if $T_\nat\models\Phi^*$. There is thus one fixed closed set of traces for which it is as hard as truth in second-order arithmetic to decide whether a given depth-one sentence is true in it.

It also follows from the theorem that the depth-one sentences that are true in all closed sets are not recursively enumerable, and that no proof system is sound and complete for them. The sentence $\Omega$ separates finitely branching systems from finite-state systems.

\begin{corollary}
  \label{cor:omega}
  The sentence $\Omega$ has a closed model but no finite-state model.
\end{corollary}

\begin{proof}
  Suppose that $T(\K)\models\Omega$ for a finite-state system~$\K$. Since $T(\K)$ is closed, \cref{lem:translation} implies that a sentence $\Phi$ of second-order arithmetic is true if and only if $T(\K)\models\Phi^*$. The latter is decidable~\cite{ClarksonFKMRS14,FinkbeinerRS15}, but truth in second-order arithmetic is not.
\end{proof}
 \section{Arbitrary sets of traces}
\label{sec:arbitrary}

The constructions in \cref{sec:main,sec:closed} use limits. What can a depth-one sentence express if limits may be missing? In this section, we study satisfiability by arbitrary sets of traces. A depth-one sentence is \emph{valid} if it is true in all nonempty sets of traces. We prove that valid sentences have finite proofs. It follows that satisfiability is in $\Pi^0_1$, which matches the known lower bound, and that no sentence keeps a chain finite as the formula $\gap$ does in closed sets.

\subsection{Proof system}
\label{sec:proofsystem}

A depth-one sentence can be read as a sentence of first-order logic with one sort for traces and one sort for positions, in which $\F$ is an existential quantifier over positions. For example, $\F(a_x\land b_y)$ states that there is a position~$p$ such that $a$ holds at position $p$ of~$x$ and $b$ holds at position $p$ of~$y$, and an atom $a_x$ outside of $\F$ states that $a$ holds at position~$0$ of~$x$. The following proof system works with depth-one sentences directly. It extends a proof system of first-order logic by four axioms for~$\F$. One can also translate depth-one sentences into first-order logic and use a proof system there. The system below shows in addition which properties of the operator $\F$ are sufficient.

The system uses a more general syntax than depth-one sentences. In this subsection, $\AP$ is a fixed set of propositions that is finite or countably infinite. A \emph{formula} is built from atoms $a_x$ and formulas $\F\beta$ by the connectives $\lnot$ and~$\lor$ and the quantifier~$\forall$, where $\beta$ is a Boolean combination of atoms. The other connectives and $\exists$ are abbreviations, and $\bot$ abbreviates a contradiction $a_x\land\lnot a_x$. An atom outside of $\F$ refers to position~$0$. A \emph{sentence} is a formula without free variables. Every sentence is equivalent to a depth-one sentence, because the quantifiers can be moved to the front. A model of a set $\Gamma$ of sentences is a set of traces in which all sentences in $\Gamma$ are true. The formula $\varphi[y/x]$ results from $\varphi$ if every free occurrence of $x$ is replaced by~$y$.

\begin{definition}[System $\sysD$]
  \label{def:system}
  The axioms of $\sysD$ are all formulas of the following forms, where $\varphi,\psi$ are formulas and $\beta,\gamma$ are Boolean combinations of atoms.
  \begin{enumerate}[({A}1)]
    \item instances of propositional tautologies
    \item $\forall x\,\varphi\to\varphi[y/x]$, where $y$ is free for $x$ in $\varphi$
    \item $\forall x\,(\varphi\to\psi)\to(\varphi\to\forall x\,\psi)$, where $x$ is not free in $\varphi$
    \item $\beta\to\F\beta$
    \item $\F\beta\to\F\gamma$, where $\beta\to\gamma$ is a propositional tautology
    \item $\F(\beta\lor\gamma)\to\F\beta\lor\F\gamma$
    \item $\lnot\F\bot$
  \end{enumerate}
  The system has two rules.
  \begin{enumerate}[({R}1)]
    \item From $\varphi$ and $\varphi\to\psi$ infer $\psi$.
    \item From $\varphi$ infer $\forall x\,\varphi$.
  \end{enumerate}
  For a set $\Gamma$ of sentences and a sentence~$\varphi$, we write $\Gamma\vdash\varphi$ if $\varphi$ has a proof in $\sysD$ from the sentences in~$\Gamma$.
\end{definition}

Axioms (A1) to (A3) and both rules are those of first-order logic. Axioms (A4) to (A7) describe $\F$ as an existential quantifier over positions, where (A4) expresses that $0$ is a position. The system is finitary, that is, its axioms are decidable and its rules have finitely many premises. When we state that no proof system exists, we mean that there is none in which proofs are finite objects and an algorithm decides whether a given object is a proof.

\begin{theorem}[Soundness and completeness]
  \label{thm:system}
  Let $\Gamma$ be a set of sentences and $\varphi$ a sentence. Then $\Gamma\vdash\varphi$ if and only if $\varphi$ is true in every model of $\Gamma$.
\end{theorem}

\begin{proof}[Proof idea]
  The axioms are sound and the rules preserve truth. For completeness, suppose that $\Gamma\nvdash\varphi$. A Henkin construction provides a maximal consistent set $\Delta$ containing $\Gamma\cup\{\lnot\varphi\}$. Its variables will name the traces of a model. To define the positions, each $\F\beta\in\Delta$ needs a column satisfying $\beta$ that avoids every $\gamma$ with $\F\gamma\notin\Delta$. If finitely many such $\gamma$ ruled out $\beta$, axioms (A5) to (A7) would put some $\F\gamma$ in $\Delta$. Propositional compactness therefore supplies the column. Axiom (A4) supplies the column at position zero from the atoms of $\Delta$. Listing the chosen columns gives traces on which the formulas of $\Delta$ hold. Appendix~\ref{sec:arbitrary-proofs} gives the proof.
\end{proof}

A proof in $\sysD$ uses finitely many sentences from $\Gamma$. The theorem therefore implies compactness.

\begin{corollary}[Compactness]
  \label{cor:compactness}
  A set of depth-one sentences has a model if each of its finite subsets has a model.
\end{corollary}

As a consequence, no depth-one sentence forces a chain to be finite in all its models without a bound on the length of the chain.

\begin{corollary}
  \label{cor:finiteness}
  Let $\varphi$ be a depth-one sentence and $a$ a proposition. If $\varphi$ has models with arbitrarily many different $a$-sets, then it has a model with infinitely many different $a$-sets.
\end{corollary}

\begin{proof}
  For every $N$, let $\delta_N$ be the sentence $\exists x_1\cdots\exists x_N.\,\bigwedge_{i<j}a_{x_i}\neq a_{x_j}$. Every finite subset of $\{\varphi,\delta_1,\delta_2,\dots\}$ has a model. By compactness, the whole set has a model.
\end{proof}

Closed sets behave differently. By \cref{prop:fin}, the sentence $\forall x\,\forall y.\,\gap(x,y)$ has closed models with arbitrarily many different $c$-sets and no closed model with infinitely many.

\subsection{Complexity}
\label{sec:forever}

The proof system gives a finite certificate whenever a sentence has no model. For the converse bound, Mascle and Zimmermann~\cite{MascleZ20} describe infinite runs of two-counter machines by depth-one sentences. The machine has such a run if and only if it does not halt.

\begin{theorem}
  \label{thm:arbitrary}
  Satisfiability of depth-one sentences is $\Pi^0_1$-complete. Hardness holds even for sentences of the form $\forall x\,\forall y\,\exists z.\,\psi$.
\end{theorem}

\begin{proof}
  For membership, a sentence $\varphi$ is unsatisfiable if and only if $\vdash\lnot\varphi$, and the provable formulas are recursively enumerable. Hardness for the prefix $\forall\forall\exists^*$ follows from the reduction in~\cite{MascleZ20}. For the prefix $\forall\forall\exists$, it follows from \cref{lem:psi}~(a), because the machines that halt form a $\Sigma^0_1$-complete set.
\end{proof}

The sentences in Lemma~\ref{lem:psi} have a single existential quantifier. They use a flag to require both a successor and an initial configuration (Appendix~\ref{sec:arbitrary-proofs}). The restriction to $\F$ and $\G$ matters for these results. If the temporal operator until is allowed, satisfiability over arbitrary sets rises to $\Sigma^1_1$-completeness (Theorem~\ref{thm:until}). Until can compare the positions of two events and use that order to arrange the configurations of a run.
 \section{Quantifier prefixes}
\label{sec:prefix}

The sentences $\varphi_\M$ have the prefix $\forall\forall\exists$, and satisfiability is decidable for the prefixes in $\exists^*\forall\exists^*$~\cite{MascleZ20}. Which prefixes make satisfiability undecidable, and how hard are the others? Theorem~\ref{thm:prefix} answers this question for arbitrary and for finite sets of traces, with the cases (a) to~(d) of \cref{tab:prefix}. The prefix is fixed in this section, and the propositions are part of the input. We first explain the bounds for cases (b) and~(c), and then we prove the theorem.

\subsection{One witness and two witnesses}

Consider a sentence $\forall x\,\exists y.\,\psi$ and a finite model. A \emph{witness} of a trace $x$ in the model is a trace $y$ in the model for which $\psi$ is true. If we follow witnesses from any trace, we enter a cycle, and the traces on the cycle form a model. We write the cycle as a table with one row for each trace and one column for each position. By \cref{lem:columns}, whether a row is a witness for the previous row depends on the column at position~$0$ and on the set of pairs of letters that the two rows have in some common column.

We can enumerate finite tables and check each one. If no finite model exists, this search runs forever. An algorithm that always stops could instead guess the rows one after the other and keep only the set of letters in the current row. This algorithm accepts too much. In sentence~\eqref{eq:strict}, a row in which $a$ holds in some columns and not in others can be followed by a row of the same kind forever. However, each step moves a column from the letters without~$a$ to the letters with~$a$, and no finite number of columns allows infinitely many steps.

With two witnesses, a path does not suffice. The body of a sentence $\forall x\,\exists y\,\exists z.\,\psi$ can compare $y$ and~$z$, and the two witnesses of a trace must therefore be chosen together. Each of them needs two witnesses of its own. If we follow all witnesses, we obtain a tree of rows instead of a path. A branch of this tree is a play of a game, in which a \emph{builder} chooses both witnesses of the current row, and a \emph{challenger} then selects the one with which the play continues. In a finite model, all branches belong to the same table. One finite number of columns must therefore suffice for all choices of the challenger.

\subsection{The token game}

Following Bertrand et al.~\cite{BertrandDGGP19}, we represent each column by a token, and we play this game for any number of witnesses. Consider a sentence $\exists d_1\cdots\exists d_l\,\forall x\,\exists y_1\cdots\exists y_k.\,\psi$, to which we add an unused variable $d_1$ if $l=0$. The game is played with $N\geq 1$ tokens. At the start, the builder gives each token the letters of the rows $d_1,\dots,d_l$ in its column and marks at least one token as position~$0$. Marked tokens always receive the same letters. The challenger selects one of these rows as the current row. In each round, the builder gives each token a tuple $(b_1,\dots,b_k)$ of letters, which are the letters of $k$ witnesses of the current row in its column. The body $\psi$ must be true for the rows $d_1,\dots,d_l$, the current row, and these witnesses. The challenger then selects one witness, which becomes the current row. The builder wins if the play continues forever.

\begin{restatable}{lemma}{lemfinpop}
  \label{lem:finite-population-model}
  The sentence has a finite model if and only if the builder has a winning strategy for some finite $N\geq 1$.
\end{restatable}

Given a finite model, position~$0$ and one position for each column that occurs in the model suffice by \cref{lem:columns}. The builder takes one token for each of them and chooses all witnesses in the model. Conversely, for a winning strategy with $N$ tokens, we fix the columns once and take every row that the challenger can reach when the builder follows the strategy. These are finitely many rows, because a row consists of $N$ letters. They form a model, because whenever the builder chooses $k$ witnesses for a row, the challenger can select any of them.

\subsection{Finite capacity}

The number of tokens is not known in advance. To decide whether some number suffices, we play the game on sets of states. The \emph{state} of a token consists of its mark, its letters for the rows $d_1,\dots,d_l$, and its letter in the current row. After a move of the builder, it also contains the tuple $(b_1,\dots,b_k)$. The \emph{support} is the set of states in which there is a token. By \cref{lem:columns}, the support determines whether the body is true. In the game on supports, the builder chooses the new support instead of a tuple for each token. Every move leads from a support $S$ to a support~$S'$, and its \emph{transfer graph} $G\subseteq S\times S'$ contains an edge from a state to each state that a token can reach from it by this move. Tokens \emph{realize} the move if they move along the edges of~$G$ and every edge is used by some token.

A play yields supports $S_0,S_1,S_2,\dots$ and transfer graphs $G_t\subseteq S_t\times S_{t+1}$. An \emph{accumulator} is a sequence of sets $T_t\subseteq S_t$ such that every edge of $G_t$ that starts in $T_t$ ends in~$T_{t+1}$. It has an \emph{entry} at time~$t$ if some edge of $G_t$ leads from a state outside of $T_t$ to a state in~$T_{t+1}$. Suppose that $N$ tokens realize all moves of the play. A token in the accumulator never leaves it, and at every entry, a further token joins it. The accumulator therefore has at most $N$ entries. In sentence~\eqref{eq:strict}, the states with the proposition~$a$ form an accumulator that has an entry in every round. In the \emph{finite-capacity game}~\cite{BertrandDGGP19}, the builder wins a play on supports if the play continues forever and every accumulator has finitely many entries.

\begin{restatable}{lemma}{lemcapacity}
  \label{lem:capacity-realization}
  The builder wins the finite-capacity game if and only if the builder wins the game on $N$ tokens for some finite $N$.
\end{restatable}

One direction is the observation above. For the other direction, a deterministic parity automaton reads the transfer graphs of a play and accepts if every accumulator has finitely many entries~\cite{BertrandDGGP19}. The finite-capacity game is therefore a parity game, and a builder who wins it has a winning strategy with finite memory. Let $B$ be the number of combinations of a position of the game, a memory state of the strategy, and a set of states. On every play of this strategy, every accumulator has at most $B$ entries. If it had more, then the position, the memory state, and the set~$T_t$ would be the same at two entries. The challenger could repeat the part of the play between them forever, and the accumulator would have infinitely many entries, although the strategy is winning. The bound~$B$ is therefore the same for all plays. Let $q\geq 2$ be a bound on the number of states. With $4q^{B+2}$ tokens, the builder can divide the tokens in each state evenly among the edges that leave it, and every edge of every play receives a token.

By the two lemmas, a sentence has a finite model if and only if the builder wins the finite-capacity game. The number $q$ is at most exponential in the length of the sentence, also if $l$ and~$k$ are part of the input. The parity automaton has $2^{O(q^4)}$ states and $O(q^2)$ priorities, and the parity game can be solved in doubly exponential time. For $k=1$, the challenger has no choice after the start. The builder then wins if and only if, after its first move, some path from each of the $l$ starting rows of the parity game leads to a cycle on which the builder wins, and a nondeterministic algorithm guesses these paths in exponential space (Appendix~\ref{sec:prefix-upper}).

Over arbitrary sets of traces, a model can have infinitely many columns. Every state can then hold infinitely many tokens, and accumulators impose no condition. The builder wins every play on supports that continues forever, and the same bounds follow (Corollary~\ref{cor:arbitrary-prefix}). The doubly exponential bound also follows from the algorithm of Mascle and Zimmermann~\cite[Theorem~11]{MascleZ20}. Their algorithm guesses a collection of sets of columns in which every witness has witnesses of its own. For each choice of the letters of $d_1,\dots,d_l$, one can instead start with all sets of columns for which the body is true, and remove those with a witness that has no witnesses left, until nothing changes.

\subsection{Lower bounds}

The positions of a trace can represent the cells of a tape of exponential length. At each position, propositions give the address of a cell in binary and its symbol. A trace then represents a configuration of a Turing machine, and a formula with $\G$ compares two traces cell by cell. With one witness, the witness represents the next configuration of a deterministic machine. A binary clock on the tape increases with every step. Every sequence of witnesses therefore reaches an accepting configuration, whose witness must represent the initial configuration. With two witnesses, a trace can require both successors of a universal configuration of an alternating machine. Each trace for a configuration has two witnesses, a trace for the initial configuration and a copy of itself that is marked for checking, whose witnesses represent the successors. Alternating machines with exponential space accept the languages in $\TWOEXPTIME$~\cite{ChandraKS81}. In both reductions, satisfiable sentences have finite models (Appendix~\ref{sec:prefix-lower}).

\subsection{Classification}

\begin{proof}[Proof of Theorem~\ref{thm:prefix}]
  For case~(a), let $T$ be a model of a sentence with the prefix $\exists^l\forall^m$. We keep the traces that $T$ provides for the existential variables, or any one trace if $l=0$. These traces form a model, because every assignment of them to the universal variables is also an assignment in~$T$. There are at most $\max(l,1)^m$ such assignments, which is a constant. By \cref{lem:columns}, it suffices to keep position~$0$ and, for each assignment and each subformula $\F\beta$ of the body that is true under it, one position at which $\beta$ holds. Repeating the last of these positions forever gives a finite-state model with finitely many traces. The three problems therefore coincide for this prefix. A table of polynomial size describes the model, and a nondeterministic algorithm can guess and check this table. For hardness, a propositional formula is satisfiable if and only if the sentence that has this formula as its body, with all propositions on one variable and outside of~$\F$, has a model.

  For cases (b) and~(c), Theorem~\ref{thm:capacity-upper} gives the upper bounds for finite satisfiability, and Corollary~\ref{cor:arbitrary-prefix} gives them for satisfiability. Both results treat $l$ and $k$ as part of the input. Theorem~\ref{thm:witness-lower} gives the lower bounds for the prefixes $\forall\exists$ and $\forall\exists\exists$, for satisfiability, finite satisfiability, and finite-state satisfiability. Additional quantifiers whose variables do not occur in the body yield the lower bounds for the other prefixes of these cases.

  Every remaining prefix $w$ contains at least two universal quantifiers and an existential quantifier after a universal one. It therefore contains $\forall\forall\exists$ or $\forall\exists\forall$ as a subsequence. Additional quantifiers reduce the hardness claims for~$w$ to these two prefixes. For finite satisfiability and finite-state satisfiability, the body of $\varphi_\M$ in Theorem~\ref{thm:main} has the form $\psi_1(x,y)\land\psi_2(x,z)$. With this body, the prefixes $\forall x\,\forall y\,\exists z$ and $\forall x\,\exists z\,\forall y$ give equivalent sentences. Membership holds as in Corollary~\ref{cor:complete}, by enumerating the finite sets of ultimately periodic traces or the finite-state systems.

  For satisfiability, membership in $\Pi^0_1$ and hardness for the prefix $\forall\forall\exists$ are stated in Theorem~\ref{thm:arbitrary}. For the prefix $\forall\exists\forall$, we reduce from first-order logic. Satisfiability of first-order sentences is $\Pi^0_1$-hard, and it remains $\Pi^0_1$-hard for the sentences with the prefix $\forall\exists\forall$, unary relation symbols, and one binary relation symbol~\cite[Section~6]{Goldfarb84}. Proposition~\ref{prop:fo} translates these sentences into depth-one sentences with the same prefix and preserves satisfiability.
\end{proof}

Case~(a) is consistent with the result that satisfiability is $\NEXPTIME$-complete for the depth-one sentences with a prefix in $\exists^*\forall^*$~\cite[Theorem~12]{MascleZ20}. There, the prefix is part of the input. For fixed $l$ and~$m$, a model needs only a constant number of traces, and the number of assignments to the universal variables is a constant as well.

Goldfarb's classification of first-order satisfiability with equality places the same prefixes on the undecidable side~\cite{Goldfarb84}. One universal quantifier does not suffice for the reduction in \cref{sec:main}, because a sentence with the prefix $\forall\exists^+$ cannot require that the sets of a model form a chain, except in trivial cases (Appendix~\ref{sec:consequences}). The second universal quantifier is needed only for a fixed condition. Let $\chi$ be the sentence $\forall x\,\forall y.\,\bigwedge_{i=1}^3\gap_i(x,y)$. The sentence $\varphi_\M$ is equivalent to the conjunction of $\chi$ and a sentence with the prefix $\forall\exists$. By Theorem~\ref{thm:main}, it is therefore undecidable whether a sentence with the prefix $\forall\exists$ has a finite model that satisfies~$\chi$.

\subsection{Finite sets and finite-state systems}

For finite-state systems, cases (b) and~(c) remain open. The algorithms above search for finitely many rows. With a single universal quantifier, a finite-state model need not contain a finite one.

\begin{proposition}
  \label{prop:separation}
  \begin{enumerate}[(a)]
    \item The sentence $\forall x\,\exists y.\;a_x\subsetneq a_y$ has a model but no closed model~\cite{MascleZ20}.
    \item The sentence $\forall x\,\exists y.\;b_y\neq\emptyset\,\land\,(b_x\neq\emptyset\to a_x\subsetneq a_y)$ has a finite-state model but no finite model.
  \end{enumerate}
\end{proposition}

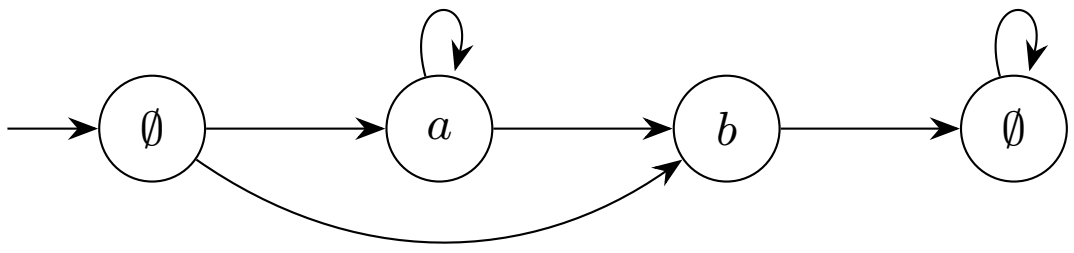
\begin{figure}
  \centering
  \begin{tikzpicture}[->,>={Stealth[length=2mm]},node distance=1.9cm,font=\small,
      st/.style={circle,draw,minimum size=7mm,inner sep=0pt}]
    \node[st] (r) {$\emptyset$};
    \node[st,right of=r] (a) {$a$};
    \node[st,right of=a] (b) {$b$};
    \node[st,right of=b] (e) {$\emptyset$};
    \draw ([xshift=-6mm]r.west) -- (r);
    \draw (r) -- (a);
    \draw (a) -- (b);
    \draw (b) -- (e);
    \draw (a) edge[loop above] (a);
    \draw (e) edge[loop above] (e);
    \draw (r) edge[bend right=35] (b);
  \end{tikzpicture}
  \caption{A finite-state system that satisfies the sentence in \cref{prop:separation}~(b). Each state is labeled with the propositions that hold in it.}
  \label{fig:separation}
\end{figure}
 
\begin{proof}
  For (a), take all traces on which $a$ holds exactly on a finite prefix. In a closed set, some trace has a lexicographically maximal sequence of truth values for $a$, with true ordered above false~\cite{MascleZ20}. Its $a$-set has no proper extension in the model.

  For (b), the system in Figure~\ref{fig:separation} has a trace $t_i$ for every $i\geq 0$, on which $a$ holds at the positions $1,\ldots,i$ and $b$ holds at position $i+1$. The witness of $t_i$ is $t_{i+1}$. On the remaining trace, $a$ holds at all positive positions and $b$ never holds, and $t_0$ is its witness. Conversely, every model of the sentence contains a trace with a nonempty $b$-set. Following witnesses from this trace gives a strictly increasing sequence of $a$-sets.
\end{proof}
 \section{Discussion}
\label{sec:discussion}

\subsection{Consequences}

Because finite-state satisfiability is undecidable, no computable function bounds the size of finite-state models.

\begin{corollary}
  \label{cor:bound}
  There is no computable function $f$ such that every depth-one sentence $\varphi$ with a finite-state model has a finite-state model $T(\K)$ in which $\K$ has at most $f(\varphi)$ states.
\end{corollary}

\begin{proof}
  Given such a function, one could decide whether $\varphi$ has a finite-state model by checking all systems with at most $f(\varphi)$ states.
\end{proof}

For the sentences $\varphi_\M$ there is also a direct bound. If $\M$ halts after $h$ steps, then every finite-state system that satisfies $\varphi_\M$ has at least $h+1$ states (Appendix~\ref{sec:consequences}).

\begin{corollary}
  \label{cor:proofs}
  No proof system is sound and complete for the depth-one sentences that are true in all finite-state systems. The same holds for the depth-one sentences that are true in all finite sets of traces.
\end{corollary}

\begin{proof}
  The sentences that have a proof are recursively enumerable. The negation of $\varphi_\M$ is equivalent to a depth-one sentence. By \cref{thm:main}, it is true in all finite-state systems if and only if $\M$ does not halt. The machines that do not halt are not recursively enumerable. The argument for finite sets of traces is the same.
\end{proof}

Trakhtenbrot's theorem gives the corresponding obstruction for first-order sentences over finite structures~\cite[Theorem~9.2]{Libkin04}. Appendix~\ref{sec:fo} translates those sentences into depth-one HyperLTL. Appendix~\ref{sec:every} gives the first of the two shorter proofs of Theorem~\ref{thm:intro} from the introduction. This proof does not use limits, and it also applies to classes of models that are not closed, such as the $\omega$-regular sets of traces.

\subsection{Related logics}

For LTL, satisfiability is $\NP$-complete at depth one and $\mathrm{PSPACE}$-complete at depth two with until~\cite{DemriS02}. Higher-order arithmetic also measures the complexity of other logics for hyperproperties. Finite-state satisfiability is equivalent to truth in second-order arithmetic for logics of asynchronous hyperproperties~\cite{RegaudZ26}. Satisfiability and finite-state satisfiability are equivalent to truth in third-order arithmetic for second-order HyperLTL~\cite{FrenkelRZ26}, which adds quantifiers over sets of traces, and for LTL with synchronous team semantics and Boolean negation, even at depth two with $\F$ as the only temporal operator~\cite{Lueck20}. In team semantics, disjunction and negation act as quantifiers over sets of traces. HyperLTL quantifies only over single traces, and in our proof, the complexity comes from the limits in a closed model.

Several logics describe sets of traces in first-order logic. Finkbeiner and Zimmermann~\cite{FinkbeinerZ17} characterize HyperLTL by a fragment of first-order logic over traces and positions, and hypertrace logic~\cite{BartocciFHNO22,ChalupaHO25} also quantifies over both. Beutner et al.~\cite{BeutnerCFHK22} translate sentences whose body is a safety property into first-order logic, and Beutner and Finkbeiner~\cite{BeutnerF24} implement such a translation. Satisfiability is decidable for depth-one sentences with the prefix $\forall^*\exists^*$ whose body is a single formula $\G\beta$ or a conjunction of formulas $\F\beta$~\cite{BeutnerCFHK22}. Our sentences combine both operators, as sentence~\eqref{eq:strict} does. Zhan et al.~\cite{ZhanTG26} give a complete proof system for HyperLTL with infinitary rules. Ours is finitary and complete only for depth-one sentences.

\subsection{Open problems}

\subparagraph*{One universal quantifier over a finite-state system.}
For $\exists^*\forall\exists^+$, we can decide whether a sentence has a finite set of traces as a model. Does some finite-state system satisfy the sentence? The question is open even for $\forall x\,\exists y.\,\psi$. If a trace occurs twice on a path of witnesses for this prefix, the traces between the two occurrences form a finite model. When there is no finite model, every such path in a finite-state model must therefore contain infinitely many distinct traces. Their limits must have witnesses as well, as in Proposition~\ref{prop:separation}(b).

One case is decidable. Suppose that the body requires the chosen witness $y$ to satisfy $\G\alpha(x,y)$ and all tests $\F\beta$ in the remaining condition occur positively. Then every sentence of this form with prefix $\forall x\,\exists y$ that has a closed model already has a finite model of ultimately periodic traces. Satisfiability for closed sets, finite-state systems, and finite sets is $\PSPACE$-complete (Theorem~\ref{thm:positive-eventualities}).

\subparagraph*{Until.}
For arbitrary sets of traces, until at depth one makes satisfiability $\Sigma^1_1$-complete (Theorem~\ref{thm:until}). With until, it is open whether satisfiability is decidable for $\exists^*\forall\exists^*$~\cite{MascleZ20}.
 
\section*{Use of generative AI}

Parts of the proofs were discovered during brainstorming with Claude Opus~5.5. 
\bibliography{refs}

\begin{thebibliography}{10}

\bibitem{AlpernS85}
Bowen Alpern and Fred~B. Schneider.
\newblock Defining liveness.
\newblock {\em Information Processing Letters}, 21(4):181--185, 1985.
\newblock \href {https://doi.org/10.1016/0020-0190(85)90056-0}
  {\path{doi:10.1016/0020-0190(85)90056-0}}.

\bibitem{AlurH94}
Rajeev Alur and Thomas~A. Henzinger.
\newblock A really temporal logic.
\newblock {\em Journal of the {ACM}}, 41(1):181--204, 1994.
\newblock \href {https://doi.org/10.1145/174644.174651}
  {\path{doi:10.1145/174644.174651}}.

\bibitem{BartocciFHNO22}
Ezio Bartocci, Thomas Ferr{\`e}re, Thomas~A. Henzinger, Dejan Nickovic, and
  Ana~Oliveira da~Costa.
\newblock Flavors of sequential information flow.
\newblock In {\em Verification, Model Checking, and Abstract Interpretation
  ({VMCAI} 2022)}, Lecture Notes in Computer Science, pages 1--19. Springer,
  2022.
\newblock \href {https://doi.org/10.1007/978-3-030-94583-1_1}
  {\path{doi:10.1007/978-3-030-94583-1_1}}.

\bibitem{BertrandDGGP19}
Nathalie Bertrand, Miheer Dewaskar, Blaise Genest, Hugo Gimbert, and
  Adwait~Amit Godbole.
\newblock Controlling a population.
\newblock {\em Logical Methods in Computer Science}, 15(3):6:1--6:30, 2019.
\newblock \href {https://doi.org/10.23638/LMCS-15(3:6)2019}
  {\path{doi:10.23638/LMCS-15(3:6)2019}}.

\bibitem{BeutnerCFHK22}
Raven Beutner, David Carral, Bernd Finkbeiner, Jana Hofmann, and Markus
  Kr{\"o}tzsch.
\newblock Deciding hyperproperties combined with functional specifications.
\newblock In {\em 37th Annual {ACM/IEEE} Symposium on Logic in Computer Science
  ({LICS} 2022)}, pages 1--13. ACM, 2022.
\newblock \href {https://doi.org/10.1145/3531130.3533369}
  {\path{doi:10.1145/3531130.3533369}}.

\bibitem{BeutnerF24}
Raven Beutner and Bernd Finkbeiner.
\newblock Checking satisfiability of hyperproperties using first-order logic.
\newblock In {\em Automated Technology for Verification and Analysis ({ATVA}
  2024)}, Lecture Notes in Computer Science, pages 198--211. Springer, 2025.
\newblock \href {https://doi.org/10.1007/978-3-031-78750-8_10}
  {\path{doi:10.1007/978-3-031-78750-8_10}}.

\bibitem{ChalupaHO25}
Marek Chalupa, Thomas~A. Henzinger, and Ana~Oliveira da~Costa.
\newblock Flavors of quantifiers in hyperlogics.
\newblock In {\em 45th {IARCS} Annual Conference on Foundations of Software
  Technology and Theoretical Computer Science ({FSTTCS} 2025)}, volume 360 of
  {\em LIPIcs}, pages 20:1--20:18. Schloss Dagstuhl -- Leibniz-Zentrum f{\"u}r
  Informatik, 2025.
\newblock \href {https://doi.org/10.4230/LIPIcs.FSTTCS.2025.20}
  {\path{doi:10.4230/LIPIcs.FSTTCS.2025.20}}.

\bibitem{ChandraKS81}
Ashok~K. Chandra, Dexter~C. Kozen, and Larry~J. Stockmeyer.
\newblock Alternation.
\newblock {\em Journal of the ACM}, 28(1):114--133, 1981.
\newblock \href {https://doi.org/10.1145/322234.322243}
  {\path{doi:10.1145/322234.322243}}.

\bibitem{ClarksonFKMRS14}
Michael~R. Clarkson, Bernd Finkbeiner, Masoud Koleini, Kristopher~K. Micinski,
  Markus~N. Rabe, and C{\'e}sar S{\'a}nchez.
\newblock Temporal logics for hyperproperties.
\newblock In {\em Principles of Security and Trust ({POST} 2014)}, volume 8414
  of {\em Lecture Notes in Computer Science}, pages 265--284. Springer, 2014.
\newblock \href {https://doi.org/10.1007/978-3-642-54792-8_15}
  {\path{doi:10.1007/978-3-642-54792-8_15}}.

\bibitem{ClarksonS10}
Michael~R. Clarkson and Fred~B. Schneider.
\newblock Hyperproperties.
\newblock {\em Journal of Computer Security}, 18(6):1157--1210, 2010.
\newblock \href {https://doi.org/10.3233/JCS-2009-0393}
  {\path{doi:10.3233/JCS-2009-0393}}.

\bibitem{DemriS02}
St{\'e}phane Demri and Philippe Schnoebelen.
\newblock The complexity of propositional linear temporal logics in simple
  cases.
\newblock {\em Information and Computation}, 174(1):84--103, 2002.
\newblock \href {https://doi.org/10.1006/inco.2001.3094}
  {\path{doi:10.1006/inco.2001.3094}}.

\bibitem{EmersonH86}
E.~Allen Emerson and Joseph~Y. Halpern.
\newblock ``{Sometimes}'' and ``{Not Never}'' revisited: On branching versus
  linear time temporal logic.
\newblock {\em Journal of the {ACM}}, 33(1):151--178, 1986.
\newblock \href {https://doi.org/10.1145/4904.4999}
  {\path{doi:10.1145/4904.4999}}.

\bibitem{FinkbeinerH16}
Bernd Finkbeiner and Christopher Hahn.
\newblock Deciding hyperproperties.
\newblock In {\em 27th International Conference on Concurrency Theory ({CONCUR}
  2016)}, volume~59 of {\em LIPIcs}, pages 13:1--13:14. Schloss Dagstuhl --
  Leibniz-Zentrum f{\"u}r Informatik, 2016.
\newblock \href {https://doi.org/10.4230/LIPIcs.CONCUR.2016.13}
  {\path{doi:10.4230/LIPIcs.CONCUR.2016.13}}.

\bibitem{FinkbeinerRS15}
Bernd Finkbeiner, Markus~N. Rabe, and C{\'e}sar S{\'a}nchez.
\newblock Algorithms for model checking {HyperLTL} and {HyperCTL}{$^*$}.
\newblock In {\em Computer Aided Verification ({CAV} 2015)}, volume 9206 of
  {\em Lecture Notes in Computer Science}, pages 30--48. Springer, 2015.
\newblock \href {https://doi.org/10.1007/978-3-319-21690-4_3}
  {\path{doi:10.1007/978-3-319-21690-4_3}}.

\bibitem{FinkbeinerZ17}
Bernd Finkbeiner and Martin Zimmermann.
\newblock The first-order logic of hyperproperties.
\newblock In {\em 34th Symposium on Theoretical Aspects of Computer Science
  ({STACS} 2017)}, volume~66 of {\em LIPIcs}, pages 30:1--30:14. Schloss
  Dagstuhl -- Leibniz-Zentrum f{\"u}r Informatik, 2017.
\newblock \href {https://doi.org/10.4230/LIPIcs.STACS.2017.30}
  {\path{doi:10.4230/LIPIcs.STACS.2017.30}}.

\bibitem{FortinKTZ25}
Marie Fortin, Louwe~B. Kuijer, Patrick Totzke, and Martin Zimmermann.
\newblock {HyperLTL} satisfiability is highly undecidable, {HyperCTL}{$^*$} is
  even harder.
\newblock {\em Logical Methods in Computer Science}, 21(1), 2025.
\newblock Paper 3.
\newblock \href {https://doi.org/10.46298/lmcs-21(1:3)2025}
  {\path{doi:10.46298/lmcs-21(1:3)2025}}.

\bibitem{FrenkelRZ26}
Hadar Frenkel, Ga{\"e}tan Regaud, and Martin Zimmermann.
\newblock The complexity of second-order {HyperLTL}.
\newblock {\em Logical Methods in Computer Science}, 22(1):26:1--26:54, 2026.
\newblock \href {https://doi.org/10.46298/lmcs-22(1:26)2026}
  {\path{doi:10.46298/lmcs-22(1:26)2026}}.

\bibitem{GoguenM82}
Joseph~A. Goguen and Jos{\'e} Meseguer.
\newblock Security policies and security models.
\newblock In {\em 1982 {IEEE} Symposium on Security and Privacy}, pages 11--20.
  IEEE, 1982.
\newblock \href {https://doi.org/10.1109/SP.1982.10014}
  {\path{doi:10.1109/SP.1982.10014}}.

\bibitem{Goldfarb84}
Warren~D. Goldfarb.
\newblock The unsolvability of the {G{\"o}del} class with identity.
\newblock {\em Journal of Symbolic Logic}, 49(4):1237--1252, 1984.
\newblock \href {https://doi.org/10.2307/2274274} {\path{doi:10.2307/2274274}}.

\bibitem{Jurdzinski00}
Marcin Jurdzi{\'n}ski.
\newblock Small progress measures for solving parity games.
\newblock In {\em 17th Annual Symposium on Theoretical Aspects of Computer
  Science ({STACS} 2000)}, volume 1770 of {\em Lecture Notes in Computer
  Science}, pages 290--301. Springer, 2000.
\newblock \href {https://doi.org/10.1007/3-540-46541-3_24}
  {\path{doi:10.1007/3-540-46541-3_24}}.

\bibitem{Libkin04}
Leonid Libkin.
\newblock {\em Elements of Finite Model Theory}.
\newblock Springer, 2004.
\newblock \href {https://doi.org/10.1007/978-3-662-07003-1}
  {\path{doi:10.1007/978-3-662-07003-1}}.

\bibitem{Lueck20}
Martin L{\"u}ck.
\newblock On the complexity of linear temporal logic with team semantics.
\newblock {\em Theoretical Computer Science}, 837:1--25, 2020.
\newblock \href {https://doi.org/10.1016/j.tcs.2020.04.019}
  {\path{doi:10.1016/j.tcs.2020.04.019}}.

\bibitem{MascleZ20}
Corto Mascle and Martin Zimmermann.
\newblock The keys to decidable {HyperLTL} satisfiability: Small models or very
  simple formulas.
\newblock In {\em 28th {EACSL} Annual Conference on Computer Science Logic
  ({CSL} 2020)}, volume 152 of {\em LIPIcs}, pages 29:1--29:16. Schloss
  Dagstuhl -- Leibniz-Zentrum f{\"u}r Informatik, 2020.
\newblock \href {https://doi.org/10.4230/LIPIcs.CSL.2020.29}
  {\path{doi:10.4230/LIPIcs.CSL.2020.29}}.

\bibitem{Minsky67}
Marvin~L. Minsky.
\newblock {\em Computation: Finite and Infinite Machines}.
\newblock Prentice-Hall, 1967.

\bibitem{Pnueli77}
Amir Pnueli.
\newblock The temporal logic of programs.
\newblock In {\em 18th Annual Symposium on Foundations of Computer Science
  ({FOCS} 1977)}, pages 46--57. IEEE, 1977.
\newblock \href {https://doi.org/10.1109/SFCS.1977.32}
  {\path{doi:10.1109/SFCS.1977.32}}.

\bibitem{RegaudZ26}
Ga{\"e}tan Regaud and Martin Zimmermann.
\newblock The complexity of generalized {HyperLTL} with stuttering and
  contexts.
\newblock {\em Logical Methods in Computer Science}, 22(4), 2026.
\newblock Paper 13.
\newblock \href {https://doi.org/10.46298/lmcs-22(4:13)2026}
  {\path{doi:10.46298/lmcs-22(4:13)2026}}.

\bibitem{Simpson09}
Stephen~G. Simpson.
\newblock {\em Subsystems of Second Order Arithmetic}.
\newblock Cambridge University Press, 2nd edition, 2009.
\newblock \href {https://doi.org/10.1017/CBO9780511581007}
  {\path{doi:10.1017/CBO9780511581007}}.

\bibitem{SistlaC85}
A.~Prasad Sistla and Edmund~M. Clarke.
\newblock The complexity of propositional linear temporal logics.
\newblock {\em Journal of the {ACM}}, 32(3):733--749, 1985.
\newblock \href {https://doi.org/10.1145/3828.3837}
  {\path{doi:10.1145/3828.3837}}.

\bibitem{ZhanTG26}
Naijun Zhan, Wen Tang, and Dimitar Guelev.
\newblock A complete proof system for {HyperLTL}.
\newblock In {\em Automated Reasoning ({IJCAR} 2026)}, volume 16688 of {\em
  Lecture Notes in Computer Science}, pages 377--395. Springer, 2026.
\newblock \href {https://doi.org/10.1007/978-3-032-32589-1_23}
  {\path{doi:10.1007/978-3-032-32589-1_23}}.

\end{thebibliography}

\clearpage
\appendix
\section*{Appendix}
\section{Proofs for arbitrary sets of traces}
\label{sec:arbitrary-proofs}

\subsection{Completeness of the proof system}

\begin{proof}[Proof of Theorem~\ref{thm:system}]
  Soundness holds because all axioms are true in every set of traces, whatever traces their free variables stand for, and the rules preserve this property. For completeness, suppose that $\Gamma\nvdash\varphi$. We construct a model of $\Gamma\cup\{\lnot\varphi\}$ from a maximal consistent set of formulas, as in first-order logic. The variables serve as traces, and the new part is the construction of the positions. Because $\sysD$ contains the axioms and rules of first-order logic, Henkin's construction applies. The construction treats every formula $\F\beta$ as an atomic formula, whose variables are those of the atoms in~$\beta$. A substitution $\varphi[y/x]$ replaces $x$ also in these atoms, and it never captures a variable there, because $\beta$ contains no quantifiers. The construction yields a countable set $X$ of new variables, which serve as constants and are never quantified, and a maximal consistent set $\Delta\supseteq\Gamma\cup\{\lnot\varphi\}$ of formulas over~$X$. These are the formulas whose free variables belong to $X$ and whose bound variables do not. The set $\Delta$ has the following property. If $\forall x\,\psi\notin\Delta$, then $\psi[y/x]\notin\Delta$ for some $y\in X$.

  A \emph{column} is a function $v$ that assigns a letter to each variable in $X$ such that $\F\beta\in\Delta$ for every Boolean combination $\beta$ of atoms over $X$ that $v$ satisfies. The columns are the candidates for the positions of the model. For every formula $\F\beta\in\Delta$, there is a column that satisfies~$\beta$. By the compactness of propositional logic, it suffices to satisfy $\beta$ together with $\lnot\gamma_1,\dots,\lnot\gamma_n$ for any finitely many Boolean combinations $\gamma_1,\dots,\gamma_n$ with $\F\gamma_i\notin\Delta$. If this were impossible, then $\beta\to\bot\lor\gamma_1\lor\dots\lor\gamma_n$ would be a propositional tautology. By (A5), (A6), and~(A7), some $\F\gamma_i$ would belong to~$\Delta$, which is a contradiction.

  Let $v_0$ be the function with $a\in v_0(x)$ if and only if $a_x\in\Delta$. If $v_0$ satisfies $\beta$, then $\beta\in\Delta$, and $\F\beta\in\Delta$ by~(A4). Hence $v_0$ is a column. There are countably many formulas. Hence there is a sequence $v_0,v_1,v_2,\dots$ of columns such that for every $\F\beta\in\Delta$ some $v_j$ satisfies~$\beta$. For each $x\in X$, let $t_x$ be the trace with $t_x(j)=v_j(x)$, and let $T$ be the set of these traces.

  By induction on the number of connectives and quantifiers in~$\psi$, a formula $\psi$ over $X$ is true in $T$ if and only if $\psi\in\Delta$, where each variable $x$ stands for the trace~$t_x$. For atoms, this follows from the definition of~$v_0$. A formula $\F\beta$ is true if and only if some $v_j$ satisfies~$\beta$, and this holds if and only if $\F\beta\in\Delta$, because every $v_j$ is a column and because of the choice of the sequence. For connectives, the claim follows because $\Delta$ is maximal consistent. For quantifiers, it follows from~(A2) and the property of~$\Delta$. As a result, $T$ is a model of $\Gamma\cup\{\lnot\varphi\}$.
\end{proof}

\subsection{Two universal quantifiers and one existential quantifier}

Satisfiability of depth-one sentences with the prefix $\forall\forall\exists^*$ is undecidable~\cite{MascleZ20}, by sentences that describe infinite runs of two-counter machines. This reduction shows that the problem is $\Pi^0_1$-hard, because a machine has an infinite run if and only if it does not halt. We give such a sentence with one existential quantifier. It represents configurations as $\varphi_\M$ does, but it has no clock. A proposition~$b$ serves as a flag that changes with every step. Let $\same(x,y)$ be the formula $(b_x\neq\emptyset)\leftrightarrow(b_y\neq\emptyset)$, and let
\begin{align*}
  \psi_\M\;:=\;\;\forall x\,\forall y\,\exists z.\;\; & \gap_1(x,y)\,\land\,\gap_2(x,y)\,\land\,\one(x)\\
  &\land\;\bigl(\,\same(x,y)\,\to\,\lnot\same(x,z)\,\land\,\move(x,z)\,\bigr)\\
  &\land\;\bigl(\,\lnot\same(x,y)\,\to\,\init(z)\,\bigr).
\end{align*}
The variable $y$ acts as a switch. If $y$ and $x$ have the same flag, then $z$ is a successor of $x$ with the other flag. If they have different flags, then $z$ represents the initial configuration. A machine \emph{loops} if its run is infinite and visits only finitely many configurations.

\begin{lemma}
  \label{lem:psi}
  \begin{enumerate}[(a)]
    \item The sentence $\psi_\M$ has a model if and only if $\M$ does not halt.
    \item If $\M$ loops, then $\psi_\M$ has a finite-state model with finitely many traces.
    \item If $\psi_\M$ has a closed model, then $\M$ loops.
  \end{enumerate}
\end{lemma}

\begin{proof}
  Let $T$ be a model of~$\psi_\M$. For $y=x$, the sentence yields for every $x\in T$ a trace $z\in T$ with the other flag such that $\move(x,z)$ is true. The model $T$ therefore contains two traces with different flags. For these two traces, the sentence yields a trace $r_0\in T$ such that $\init(r_0)$ is true. By the first observation, there are traces $r_1,r_2,r_3,\dots$ in $T$ such that $\move(r_m,r_{m+1})$ is true for all~$m$. By the Simulation Lemma, $r_m$ represents the configuration of $\M$ after $m$ steps, and its state is not~$q_h$. Hence $\M$ does not halt.

  Conversely, suppose that $\M$ does not halt. Let $t_m$ be defined as in the proof of \cref{thm:main}, but without the clock, and let $b$ hold at position~$1$ of $t_m$ if $m$ is odd. The set of all traces $t_m$ is a model of~$\psi_\M$. For $x=t_m$, we choose $z=t_{m+1}$ if $y$ has the same flag as $x$ and $z=t_0$ otherwise. This proves~(a). The trace $t_m$ is determined by the configuration after $m$ steps and the parity of~$m$. If $\M$ loops, then there are finitely many such traces, and they form the set of traces of a finite-state system as in the proof of \cref{thm:main}. This proves~(b).

  For~(c), let $T$ be a closed model of~$\psi_\M$, and let $r_0,r_1,r_2,\dots$ be traces as in the proof of~(a). The value of counter $i$ after $m$ steps is the rank of~$r_m$ for counter~$i$. By the Gap Lemma, $T$ has only finitely many different $c^i$-sets. The ranks are therefore bounded, and the infinite run of $\M$ visits only finitely many configurations.
\end{proof}

\subsection{Next and until}
\label{sec:nextuntil}

With $\F$ and~$\G$, a depth-one sentence cannot distinguish positions other than~$0$, and the system $\sysD$ relies on this restriction. Nested next operators refer to every fixed position, and they break compactness. For a number~$m$, the formula $\X^m\beta$ is true if $\beta$ holds at position~$m$. The sentence $\exists x.\,\F\lnot a_x$ and the sentences $\forall x.\,\X^m a_x$ for all $m\in\nat$ have no common model, although finitely many of them always have one. A proof uses finitely many premises. Hence no sound finitary proof system with nested next is complete for infinite sets of premises. Zhan et al.~\cite{ZhanTG26} use a set of this kind to motivate infinitary rules. The argument does not apply to proofs of single sentences without premises.

Until has a stronger effect. A \emph{depth-one sentence with until} may contain formulas $\beta\U\gamma$, where $\beta$ and $\gamma$ are Boolean combinations of atoms. The formula $\beta\U\gamma$ is true if $\gamma$ holds at some position $j$ and $\beta$ holds at all positions before~$j$.

\begin{theorem}
  \label{thm:until}
  Satisfiability of depth-one sentences with until is $\Sigma^1_1$-complete. In particular, no finitary proof system is sound and complete for the valid depth-one sentences with until.
\end{theorem}

\begin{proof}
  Membership holds for full HyperLTL~\cite{FortinKTZ25}. For hardness, we use until to order the traces of a model like the natural numbers. We reduce from the recurrence problem for nondeterministic two-counter machines, in which a state may carry several instructions. This problem asks whether a machine has an infinite run that visits a given state $q_r$ infinitely often, and it is $\Sigma^1_1$-hard~\cite{AlurH94}. (The machines there have conditional jumps, which our instructions can simulate.) We use the propositions for states and counters and a proposition~$\tau$ that represents time. The time of a trace $x$ is the first position at which $\tau$ holds on~$x$. The formula
  \[
    x\prec y\;:=\;\;(\lnot \tau_y)\U(\tau_x\land\lnot \tau_y)
  \]
  states that the time of $x$ is smaller than the time of~$y$. The formula $\move'(x,z)$ is defined like $\move(x,z)$, with a disjunction over all instructions of all states. The sentence is the conjunction of the following requirements.
  \begin{enumerate}[(1)]
    \item Every trace has a time. The formulas $\gap_1(x,y)$, $\gap_2(x,y)$, and $\one(x)$ are true for all $x$ and~$y$.
    \item Some trace $z$ satisfies $\init(z)$, and no trace $x$ satisfies $x\prec z$.
    \item For every trace $x$ there is a trace $z$ with $x\prec z$ and $\move'(x,z)$ such that no trace $y$ satisfies $x\prec y$ and $y\prec z$.
    \item Two traces with the same time are in the same state.
    \item For every trace $x$ there is a trace $y$ with $x\prec y$ that is in state $q_r$.
  \end{enumerate}
  If the machine has a run that visits $q_r$ infinitely often, let $t_m$ be defined as in the proof of \cref{thm:main}, without the clock and with the $\tau$-set $\{m+1\}$. The set of these traces is a model.

  Conversely, let $T$ be a model. By (2), there is a trace $r_0$ with the smallest time that represents the initial configuration. By~(3), there are traces $r_1,r_2,\dots$ with $\move'(r_m,r_{m+1})$ such that no trace has a time strictly between the times of $r_m$ and $r_{m+1}$. As in the Simulation Lemma, $r_{m+1}$ represents a configuration that results from the configuration of $r_m$ by some instruction. Hence these traces represent a run of the machine. The times of $r_0,r_1,r_2,\dots$ are strictly increasing natural numbers. Every trace in $T$ therefore has the time of some~$r_m$, and by~(4) it is in the same state as~$r_m$. By~(5), infinitely many of the traces $r_m$ are in state~$q_r$.
\end{proof}
 \section{Upper bounds for one universal quantifier}
\label{sec:prefix-upper}

This appendix proves the upper bounds of Theorem~\ref{thm:prefix} in cases (b) and~(c). It defines the games of \cref{sec:prefix} in detail and proves Lemmas~\ref{lem:finite-population-model} and~\ref{lem:capacity-realization}.

\begin{theorem}
\label{thm:capacity-upper}
Finite satisfiability of depth-one sentences with prefix $\exists^l\forall\exists^k$ is decidable in doubly exponential time, with $l\geq 0$ and $k\geq 1$ part of the input. For $k=1$ it is decidable in exponential space.
\end{theorem}

We write the sentence as
\[
  \exists d_1\cdots\exists d_l\,\forall x\, \exists y_1\cdots\exists y_k.\,\psi .
\]
If $l=0$, we add a variable $d_1$ that does not occur in~$\psi$, which is possible because sets of traces are nonempty. Let $A=2^{\AP}$ be the alphabet of trace letters. By Lemma~\ref{lem:columns}, the truth of $\psi$ depends on the column at position zero and the set of columns that occur at any position. In a finite model, we can keep position zero and one occurrence of each column of the entire model. Repeating the last retained column forever preserves the truth of the sentence. Finite satisfiability thus asks for a finite table of letters, whose rows are the traces and in which one distinguished column gives the letters at position zero.

\subsection{A game on columns}

Let $N\geq 1$. We represent the columns of a table by $N$ distinguishable tokens. The builder chooses one tuple of witness rows for the current row~$x$, and the challenger chooses any one of these witnesses as the next current row. The builder must choose all $k$ rows before the challenger chooses, because the body compares the witnesses at the same position.

A token carries a bit $e$ that marks position zero. We allow several marked tokens and require them to carry the same letters, and any one of them can then serve as position zero. The token also carries a tuple $D\in A^l$ of letters of the initial witnesses $d_1,\dots,d_l$. Both $e$ and $D$ remain fixed on each token after initialization.

All tokens start in one state. The builder assigns a pair $(e,D)$ to each token, with at least one marked token and the same $D$ on every marked token. The challenger chooses an index $j\in\{1,\dots,l\}$. Each token then has state $(e,D,a)$ with $a=D_j$. The current row is then $d_j$. In this way, every initial witness must have witnesses of its own.

At a current row, the builder sends each token from its state $(e,D,a)$ to a tuple state
\[
             (e,D,a,b_1,\dots,b_k),\qquad b_i\in A .
\]
All marked tokens must reach the same tuple state. The body $\psi$ must hold on the chosen columns $(D,a,b_1,\dots,b_k)$. A propositional test outside $\F$ reads the marked column. A test $\F\beta$ holds if some chosen column satisfies $\beta$. The challenger then selects $i\in\{1,\dots,k\}$, and every token moves to $(e,D,b_i)$. The builder wins if play can continue forever.

\lemfinpop*

\begin{proof}
Given a finite model, the builder uses the finite table described above, with one token for each retained position and a mark on position zero. The builder chooses the columns of the initial witnesses at the start of the game, and at every row a tuple of witnesses from the model. The builder can then continue after every choice of the challenger.

Conversely, consider a winning strategy for $N$ tokens and the tree of plays under this strategy. The tokens keep their identities at every node of the tree, and the initialization fixes the same $l$ witness rows for the entire tree. We order the tokens with a marked token at position zero. Each current row then defines a trace if the last column is repeated forever. Consider the set of these traces from all plays. It has at most $|A|^N$ traces, and it contains all $l$ initial witnesses. For any current row, the $k$ choices of the challenger put each of its proposed witnesses in this set. The letters of these witnesses come from the same tuple assignment, and the witnesses therefore satisfy $\psi$ together with that row and the initial witnesses.
\end{proof}

\subsection{A game on sets of token states}

To decide whether any finite number of tokens suffices, we replace each assignment by its \emph{support}, the set of token states that occur. Let $Q$ contain the initial state and the three kinds of token states used above, distinguished by their kind. Each move from a support $S$ to $S'$ records a relation $G\subseteq S\times S'$ with domain $S$ and image $S'$. We call $G$ a \emph{transfer graph}. Realizing $G$ means moving at least one token along each of its edges and using only its edges.

At initialization the builder chooses the occupied pairs $(e,D)$. At a current row the builder chooses the occupied tuple states. Each tuple must extend an occupied state $(e,D,a)$, and every occupied state must have an extension. The marked-column condition and the test for $\psi$ apply to the chosen support. Each choice of the challenger still maps every state to its prescribed coordinate and therefore gives a deterministic transfer graph. The game retains the challenger's choice of index even when two choices give the same support. A builder position with no legal move is losing.

A legal infinite play gives supports $S_0,S_1,\dots$ and transfer graphs $G_t\subseteq S_t\times S_{t+1}$. An \emph{accumulator} is a sequence $T_t\subseteq S_t$ such that $G_t(T_t)\subseteq T_{t+1}$ for every $t$. It has an \emph{entry} at time $t$ if an edge of $G_t$ leads from $S_t\setminus T_t$ into $T_{t+1}$. If $N$ tokens realize a play, any token that enters the accumulator stays in it. Hence each accumulator has at most $N$ entry times.

For example, sentence~\eqref{eq:strict} requires $S_a(x)\subsetneq S_a(y)$. Each move preserves every position at which $a$ holds and adds at least one. For the accumulator, take the states carrying $a$ on the current row. At an intermediate tuple state take those carrying $a$ on the witness row. An entry occurs at each choice of witnesses. No finite population realizes such a play.

The builder wins a play on supports if the play continues forever and every accumulator has finitely many entries. This is the finite-capacity objective of Bertrand et al.~\cite{BertrandDGGP19}. It is an $\omega$-regular objective. A nondeterministic B\"uchi automaton guesses $T_t$ at each step, checks successor closure and accepts if entries occur infinitely often. Determinization and complementation give a finite parity game, as in~\cite[Proposition~3.8]{BertrandDGGP19}. A winning builder therefore has a finite-memory winning strategy. The objective bounds entries for each accumulator separately. A winning strategy using finite memory gives one bound for all its plays, as in the realization argument of Bertrand et al.~\cite{BertrandDGGP19}.

\lemcapacity*

\begin{proof}
A winning strategy for $N$ tokens can play the supports of its token moves. It can store the token assignments privately and update them after each challenger choice. Every such play has at most $N$ entry times in each accumulator.

For the converse, consider a finite-memory winning strategy in the game on supports. Let $H$ be the finite graph of reachable pairs consisting of an arena position and a strategy memory state, with the builder's moves fixed. Let $q=\max(2,|Q|)$ and $B=|H|2^{|Q|}$. Every accumulator on every path of $H$ has at most $B$ entry times. Let $h_t$ be the vertex of $H$ visited at time~$t$. If there were more entries, two entry times $i<j$ would satisfy $(h_i,T_i)=(h_j,T_j)$. The challenger can repeat the moves from $i$ through $j-1$ indefinitely, because the arena position and the strategy memory return to~$h_i$. The corresponding accumulator repeats an entry on each traversal, contrary to the winning objective.

The builder starts with $N=4q^{B+2}$ tokens in the initial state. Whenever the strategy prescribes a transfer graph, the builder divides the tokens at each state as evenly as possible among its outgoing edges. This choice uses only the current transfer graph. A move of the challenger has one outgoing edge per state.

Consider a finite path of this strategy and a target $v\in S_n$ at its last support. Let $U_n=\{v\}$ and $U_t=G_t^{-1}(U_{t+1})$ for $0\leq t<n$. Since each transfer graph covers its target support, every $U_t$ is nonempty. In particular, $U_0$ contains the initial state. The complements $T_t=S_t\setminus U_t$ form an accumulator up to time $n$. We extend the play and put $T_t=S_t$ for $t>n$. There are at most $B$ times before $n$ when an edge exits $U_t$ into $S_{t+1}\setminus U_{t+1}$.

Let $m_t$ count the tokens in $U_t$. Without such an exit, $m_{t+1}\geq m_t$. At an exit time, each state in $U_t$ has at least one edge into $U_{t+1}$ and at most $q$ outgoing edges in all. If it carries $h$ tokens, at least $\lfloor h/q\rfloor$ take an edge into $U_{t+1}$. Summing over at most $q$ states gives $m_{t+1}\geq m_t/q-q$. Since $m_0=N$ and there are at most $B$ exit times,
\[
    m_n \ \geq\ N/q^B-q\sum_{j=0}^{B-1}q^{-j} \ \geq\ N/q^B-2q \ \geq\ q .
\]
Thus every state in every prescribed support receives at least $q$ tokens. Because there are at most $q$ edges out of any state, the even division sends a token along every prescribed edge. This realizes the strategy with the same $N$ for every play.
\end{proof}

\begin{proof}[Proof of Theorem~\ref{thm:capacity-upper}]
Lemmas~\ref{lem:finite-population-model} and~\ref{lem:capacity-realization} give decidability. For the time bound, we use the deterministic parity monitor of Bertrand et al.~\cite[Section~4, Theorem~4.5]{BertrandDGGP19}. On a sequence of transfer graphs, the monitor detects whether some accumulator has infinitely many entries. The additional priority for reaching a target in their game is disabled here. The monitor uses $2^{O(q^4)}$ states and $O(q^2)$ priorities. Its update depends only on the chosen transfer graph, and the monitor therefore applies to our arena. We treat a position with no legal move as an immediate loss for the builder.

There are $2^{O(q^2)}$ possible transfer graphs and at most $2^{O(q)}$ support positions, up to a factor polynomial in $q+n$ for phases and indices. The parity game and its edges can therefore be constructed in time $2^{\mathrm{poly}(q+n)}$ for a sentence of length $n$. A parity game with vertex set $V$ and $p$ priorities can be solved in time $|V|^{O(p)}$~\cite{Jurdzinski00}. Here $q\leq 2^{\mathrm{poly}(n)}$, because each tuple has at most $l+k+1$ letters over the input propositions. This gives the doubly exponential time bound.

If $k=1$, the challenger has no further choice after selecting an initial witness $d_j$. A nondeterministic algorithm guesses the initial support once. For each $j$, it checks for a winning infinite path from the corresponding position of the parity game. Such a path exists exactly when a reachable cycle has winning priority, and a simple path and a simple cycle suffice. The algorithm guesses them one vertex at a time and records the start of the cycle, the least priority on the cycle, and the lengths. A vertex encoding and both counters occupy $\mathrm{poly}(q+n)$ bits. The checks for all $j$ can use the same space. Conversely, accepting paths from all the starts give a winning strategy after the common initialization. Nondeterministic exponential space equals exponential space, which gives the stated bound.
\end{proof}

\subsection{Arbitrary trace sets and fixed offsets}

\begin{corollary}
\label{cor:arbitrary-prefix}
For depth-one $\F,\G$ sentences over arbitrary trace sets, satisfiability with prefix $\exists^l\forall\exists$ is $\EXPSPACE$-complete. With prefix $\exists^l\forall\exists^k$ and $k\geq 2$, it is $\TWOEXPTIME$-complete. The upper bounds hold with $l$ and~$k$ part of the input, where $k=1$ for the first bound, and the lower bounds hold for each fixed $l$ and $k$ in the stated range. In particular, satisfiability of the depth-one sentences with a prefix in $\exists^*\forall\exists^*$ is $\TWOEXPTIME$-complete.
\end{corollary}

\begin{proof}
In the support game, we require only that the builder can keep playing forever. Given a model, the builder chooses the leading witnesses once. For each current trace, the builder chooses witnesses in the model and plays the support of their columns, with a mark on position zero. This is a legal move after every choice of the challenger.

Conversely, consider a winning strategy, and suppose that its initial support contains an unmarked state. We assign position zero to the marked state and partition the positive positions such that each unmarked state has countably infinitely many positions. The letters $D$ assigned at initialization define the leading witness traces and stay fixed along every branch.

For each move of the builder, we divide the positions of each unmarked state into countably infinite sets, one for each extension chosen by the strategy. The marked state has one extension, giving the letters at position zero. After the challenger's projection, every unmarked state still has infinitely many positions. This assigns all witness letters at each position before the challenger chooses a witness. If initialization uses only a marked state, every subsequent move has only one tuple. In this case, every position receives the letters of the marked tuple.

The current traces from all nodes form a set of traces as in Lemma~\ref{lem:finite-population-model}. The initial choices give all the leading witnesses, and the children of each node supply one tuple of witnesses that satisfies the body. This set of traces is therefore a model.

The support game with this safety objective can be solved in polynomial time in the size of the explicit arena. As in the proof of Theorem~\ref{thm:capacity-upper}, the arena has $2^{O(q)}$ positions up to a polynomial factor, and $q\leq 2^{\mathrm{poly}(n)}$ for a sentence of length~$n$, also if $l$ and~$k$ are part of the input. This gives a doubly exponential time bound in the formula length. For $k=1$ a reachable cycle from each starting row suffices, and the cycle tests take exponential space as in Theorem~\ref{thm:capacity-upper}. The matching lower bounds follow from Theorem~\ref{thm:witness-lower}.
\end{proof}

Mascle and Zimmermann also allow tests $\X^j\beta$, where $j$ is a fixed offset and $\beta$ is propositional~\cite{MascleZ20}. The upper bounds for finite and arbitrary models extend to this syntax. We use a distinct mark for every tested offset and for zero, and one more mark for ordinary positions. Every offset mark must occur at initialization. All tokens with that mark receive the same $D$. Each token keeps its mark, and at every move the tokens with the same offset mark receive the same tuple. A test $\X^j\beta$ reads the tuple marked $j$.

The placement of the tokens is fixed for the whole tree of plays. The column marked $j$ is at position~$j$. Extra tokens with that mark agree on every reached row and can be identified. The ordinary tokens are placed at the remaining positions, by a bijection if there are countably infinitely many of them. If there are finitely many, they receive distinct positions, and the unused positions are filled with copies of the column at zero. These copies preserve the truth of every $\F\beta$. For the converse, the supports from a model are legal when its tested positions carry their specified marks. For a finite model, the finite table retains all tested positions. There are at most two more marks than there are offset tests in the sentence, which preserves the bounds.
 \section{Lower bounds for one universal quantifier}
\label{sec:prefix-lower}

This appendix proves the lower bounds of Theorem~\ref{thm:prefix} in cases (b) and~(c).

\begin{theorem}
\label{thm:witness-lower}
Satisfiability of depth-one sentences is $\EXPSPACE$-hard for the prefix $\forall x\,\exists y$ and $\TWOEXPTIME$-hard for $\forall x\,\exists y\,\exists z$. Both lower bounds hold for finite, finite-state, and closed satisfiability as well.
\end{theorem}

Mascle and Zimmermann~\cite{MascleZ20} stated an $\EXPSPACE$ lower bound for arbitrary satisfiability with prefix $\exists^*\forall\exists^*$ and suggested encoding exponential-space machines. One trace can store the entire tape of such a machine. The two reductions below differ in how a model must include an initial configuration and how many successors a configuration needs.

\begin{proof}
Fix a machine $M$ with a one-sided tape. On input $w$ of length $n$, it uses at most $L=2^{p(n)}$ cells for some polynomial $p$. We take $L>n$ and $p(n)\geq 1$. Let $m\geq p(n)$ be the number of address bits. In both reductions, $m$ is polynomial in $n$.

\subparagraph*{Configurations.}
At each position of a trace $x$, an $m$-bit vector $A_x$ gives a tape address and one proposition per tape symbol gives the contents of that cell. We require exactly one symbol at each position and exactly one machine state at position~$0$. A second $m$-bit vector $H_x$ records the head address. For each head bit $h$ we require $\G h_x\lor\G\lnot h_x$. The head address is then constant along the trace. We also require $\F(A_x=H_x)$, which states that the scanned cell occurs on~$x$. Here equality of bit vectors abbreviates bitwise propositional equality.

Every witness $y$ of $x$ satisfies $\G(A_x=A_y)$. An initial trace has the initial state and head address~$0$. At addresses $i<n$, its symbol is $w_i$. At every address $i\geq n$, its symbol is blank. A copy of $x$ has the same state, head address, and tape symbol at every represented address as $x$. We express the last condition by equating the symbol bits position by position.

A single instruction of $M$ gives a depth-one formula for a step from $x$ to $y$. It checks the source and target states at position~$0$. At all positions with $A_x=H_x$, it requires the scanned symbol on $x$ and the written symbol on $y$. At all other positions it requires the same symbol on both traces. The new head address follows the instruction, with the machine's left-end convention and no wraparound at the largest address. Head moves have polynomial-size propositional formulas. For example, when adding one, bit $i$ changes exactly when every less significant bit is set. The tests on tape contents use $\G$ only on propositional formulas.

An address may occur several times or may be absent. Consider a sequence of machine steps starting at an initial trace. The address map stays fixed along it. Initially all copies of a represented cell agree, and each write updates all copies of the scanned cell. All other symbol bits are preserved. Complete the tape at absent addresses with their initial symbols. Every head address occurs on its trace, and therefore no simulated step reads or writes an absent cell. By induction, the sequence describes a run of $M$ on $w$. The same argument applies on each branch of a computation tree and allows copies of a configuration between machine steps.

\subparagraph*{One witness.}
For an $\EXPSPACE$ language, take $M$ to be a deterministic decider. Let $Q$ be its state set and $\Gamma$ its tape alphabet. Its run from the initial configuration visits at most $K=|Q|L|\Gamma|^L$ configurations. Choose $m=p(n)+k$ for a fixed $k$ large enough that $2^{2^m}>K$. A trace has one additional clock bit $b$ at each address. An $m$-bit vector $P$ is constant along the trace and names a bit of this clock.

The sentence $\forall x\,\exists y.\,\psi$ requires the configuration format on $x$ and the address equality on $x,y$. It forbids the rejecting state. If $x$ is accepting, then $y$ must be an initial trace with all clock bits zero. Otherwise the body requires a machine step from $x$ to $y$ and the clock conditions
\[
  \F(A_x=P_x) \ \land\ \G\bigl(A_x=P_x\to(\lnot b_x\land b_y)\bigr) \ \land\ \G\bigl(A_x>P_x\to(b_x\leftrightarrow b_y)\bigr).
\]
The bit named by $P_x$ changes from zero to one, and every more significant bit keeps its value. These comparisons, the machine step, and the initial tape tests all have size polynomial in $n$.

In any model, follow witnesses from any trace. Choose one position for each address that occurs. The clock bits at these positions form a binary integer, with the largest address most significant. Every step from a nonaccepting trace strictly increases this integer. The pivot address occurs, and the formula changes the clock bit at every occurrence of that address. Thus the path reaches an accepting trace, whose witness represents the initial configuration. Following witnesses again gives a run from the initial configuration that reaches acceptance. Hence $M$ accepts $w$.

Conversely, suppose $M$ accepts $w$. Use one position per address and repeat the last position forever. Include one trace for each step of the run, with the step number in the clock. Before acceptance, choose the least address whose clock bit is zero as the pivot. Binary increment satisfies the clock conditions. The run never repeats a configuration, and the chosen clock width therefore suffices. The accepting trace has the initial trace as its witness.

\subparagraph*{Two witnesses.}
By the alternating space characterization of deterministic time~\cite{ChandraKS81}, every $\TWOEXPTIME$ language has an alternating exponential-space decider $M$ that halts on every branch. We take $m=p(n)$ and give each nonhalting state two instructions for each scanned symbol, repeating an instruction if necessary. A bit at position~$0$ distinguishes two kinds of traces. Every \emph{configuration trace} requires an initial trace. A \emph{checking trace} requires the successors of the configuration it represents.

The sentence $\forall x\,\exists y\,\exists z.\,\psi$ requires the configuration format on $x$ and the address equality on both witness edges. \Cref{tab:alternating} lists its other requirements, which depend on the kind of~$x$ and on its state. The witnesses of a configuration trace are an initial configuration trace and a checking copy of~$x$. Both witnesses of a checking trace are configuration traces. In an existential state they follow one chosen instruction. In a universal state they follow the two instructions for the scanned symbol, one each. In an accepting state both witnesses copy~$x$. A checking trace in a rejecting state is forbidden.

\begin{table}[htb]
  \centering
  \caption{The witnesses of a trace~$x$ in the reduction for alternating machines. Checking traces are listed by the kind of their state. Their witnesses are configuration traces, and a step is a machine step from $x$ by an instruction for the scanned symbol.}
  \label{tab:alternating}
  \begin{tabular}{@{}lll@{}}
    \toprule
    Trace $x$ & Witness $y$ & Witness $z$ \\
    \midrule
    Configuration trace & Initial configuration trace & Checking copy of $x$ \\
    Checking trace, existential & Step by one instruction & The same step \\
    Checking trace, universal & Step by the first instruction & Step by the second instruction \\
    Checking trace, accepting & Copy of $x$ & Copy of $x$ \\
    Checking trace, rejecting & Forbidden & Forbidden \\
    \bottomrule
  \end{tabular}
\end{table}

At a nonhalting checking trace, the body takes a disjunction over the state and scanned symbol. At an existential state it takes a further disjunction over the two instruction choices. The construction uses polynomial time.

Every model contains a configuration trace, because a checking trace requires such a witness. A configuration trace then supplies an initial one. Starting from that initial trace, take the checking copy at each node. From this copy, follow one machine step at existential nodes and both at universal nodes. Each reached configuration agrees with a machine configuration by the tape argument above. None is rejecting, because each must have a checking copy. Stop each branch at an accepting configuration. Every branch from the initial configuration of $M$ halts. By K\H{o}nig's lemma the finitely branching tree is finite, and its leaves and branching choices certify that $M$ accepts.

If $M$ accepts, take a finite accepting computation tree. Use one position per tape address and repeat the last position forever. Include a configuration trace and a checking trace for each node. The root provides the initial witness at every configuration trace. At nonhalting checking traces the tree supplies the required children. At accepting checking traces both witnesses can be the node's configuration trace.

In both reductions an accepting input gives a finite set of ultimately periodic traces, which is finite-state and closed. A rejecting input has no model in any of the four classes.
\end{proof}

\section{A finite-state case with positive eventualities}
\label{sec:positive}

\begin{theorem}
\label{thm:positive-eventualities}
Consider sentences
\[
 \forall x\,\exists y.\ \G\alpha(x,y)\ \land\ B\bigl(x(0),y(0),\F\beta_1(x,y),\ldots,\F\beta_k(x,y)\bigr),
\]
where \(\alpha,\beta_1,\ldots,\beta_k\) are propositional and \(B\) is positive in the eventualities. The notation \(x(0),y(0)\) allows arbitrary Boolean tests on the initial letters. Such a sentence has a closed model if and only if it has a finite set of ultimately periodic traces as a model. Closed, finite-state, and finite satisfiability for this fragment are \(\PSPACE\)-complete.
\end{theorem}

\begin{proof}
Form the directed graph on letters with edge \(a\to b\) whenever \(\alpha(a,b)\) holds. Let \(E\) be the set of edges that lie on directed cycles, including loops. Define \(v_i\) to be true if some edge in \(E\) satisfies \(\beta_i\). Let \(H\) contain the edges \((a,b)\in E\) for which \(B(a,b,v_1,\ldots,v_k)\) holds. We claim that a closed model exists exactly when \(H\) contains a directed cycle.

Let \(T\) be a closed model. Number the strongly connected components of the letter graph in topological order, and write \(r(a)\) for the number of the component containing \(a\). The continuous function
\[
 s(t)=\sum_{j\geq 0}2^{-j-1}r(t(j))
\]
attains its maximum on the compact set \(T\). If \(x\) attains the maximum and \(y\) witnesses \(x\), then \(r(x(j))\leq r(y(j))\) at every position. Any strict inequality would give \(s(y)>s(x)\). Hence \(y\) also attains the maximum, and each edge \((x(j),y(j))\) lies within a single component and belongs to \(E\). Each eventuality true of \(x,y\) therefore has \(v_i\) true. By positivity, \(B(x(0),y(0),v_1,\ldots,v_k)\) holds. Iterating witnesses among the maximizing traces gives an infinite walk of initial letters in \(H\). Since \(H\) is finite, it has a cycle.

Conversely, construct a cyclic sequence of traces whose initial letters follow a cycle in \(H\). For each \(e\in E\), choose a cycle containing \(e\). Reserve one further position for each starting point of that cycle, and at each position follow the cycle from its assigned starting point. Use a number of traces divisible by all chosen cycle lengths, including the length of the initial cycle, and repeat the last column forever. Every consecutive pair realizes exactly the edge set \(E\), including the pair across the end of the sequence. Its eventuality values are \(v_1,\ldots,v_k\), and its initial edge belongs to \(H\). These finitely many ultimately periodic traces form a finite-state model. Both finite-state models and finite models are closed.

For the upper bound, store letters as bit vectors. An edge \(a\to b\) lies in \(E\) if and only if \(a\) is reachable from \(b\) in the letter graph. This reachability test uses polynomial space, because the graph has at most exponentially many letters. For each \(i\), we can therefore decide in polynomial space whether some edge of \(E\) satisfies \(\beta_i\). Given these truth values, the same reachability test decides whether \(H\) has a cycle.

For hardness, fix a polynomial-space deterministic decider. Encode its configurations on an input \(w\) by \(s\) bits, where \(s\) is polynomial in \(|w|\). Use letters encoding a valid configuration and an \((s+1)\)-bit counter. Simulation edges take one machine step and decrease a positive counter by one. An accepting configuration has a reset edge to the initial configuration with the counter set to its maximum. Rejecting configurations have no successors. A propositional formula \(\alpha\) of polynomial size checks these edges by comparing the two configuration encodings and the counter bits. Every cycle uses a reset, because all other edges decrease the counter. After a reset the simulation starts at the initial configuration. The counter allows more than \(2^s\) steps, enough for every halting run of the decider. Thus the graph has a cycle exactly when the decider accepts \(w\). Taking \(B\) to be true gives the claimed lower bound.
\end{proof}
 \section{First-order logic}
\label{sec:fo}

This appendix relates \cref{thm:main} to classical logic. Depth-one sentences can describe the structures of first-order logic, and in a closed set of traces, the described structure is finite. Finite-state satisfiability thus corresponds to satisfiability in finite structures, which is undecidable by Trakhtenbrot's theorem~\cite[Theorem~9.2]{Libkin04}. This yields a second proof of Theorem~\ref{thm:intro}. The rest of the paper does not depend on it. We consider first-order sentences with equality, one binary relation symbol~$E$, and unary relation symbols.

\begin{proposition}
  \label{prop:fo}
  For every first-order sentence $\chi$ of this kind one can compute a depth-one sentence $\chi^\circ$ with the following properties.
  \begin{enumerate}[(a)]
    \item The sentence $\chi$ has a model if and only if $\chi^\circ$ has a model.
    \item If $\chi$ has a finite model, then $\chi^\circ$ has a finite-state model with finitely many traces.
    \item If $\chi^\circ$ has a closed model, then $\chi$ has a finite model.
  \end{enumerate}
  If $\chi$ has the form $\forall x\,\forall y\,\exists z.\,\psi$ or the form $\forall x\,\exists z\,\forall y.\,\psi$ with quantifier-free $\psi$, then $\chi^\circ$ has the same form.
\end{proposition}

\begin{proof}
  An element of a structure is represented by a trace with a nonempty $e$-set, and different elements are represented by disjoint $e$-sets. The $r$-set of a trace contains positions from the $e$-sets of those elements to which the element is related by~$E$. For every unary symbol $P$, there is a proposition~$p$. The sentence $\chi^\circ$ results from $\chi$ if the atomic formulas are replaced as follows,
  \begin{align*}
    x=y &\quad\text{becomes}\quad e_x=e_y, & E(x,y) &\quad\text{becomes}\quad \F(r_x\land e_y), & P(x) &\quad\text{becomes}\quad p_x\neq\emptyset,
  \end{align*}
  and if the requirement is added that all traces $x$ and $y$ satisfy the formulas
  \begin{align*}
    & e_x\neq\emptyset\;\land\;\bigl(e_x=e_y\,\lor\,\G\lnot(e_x\land e_y)\bigr),\\
    & e_x=e_y\;\to\;r_x=r_y\,\land\,\textstyle\bigwedge_P(p_x\neq\emptyset\leftrightarrow p_y\neq\emptyset).
  \end{align*}
  This requirement has the form $\forall x\,\forall y.\,\psi'$, and it can be merged with $\chi$ if $\chi$ has the prefix $\forall\forall\exists$ or $\forall\exists\forall$. For the second prefix, the sentences $\forall x\,\exists z\,\forall y.\,\psi$ and $\forall x\,\forall y.\,\psi'$ together are equivalent to $\forall x\,\exists z\,\forall y.\,(\psi\land\psi')$, because $z$ does not occur in~$\psi'$.

  Suppose that $\chi$ has a model. By the L\"owenheim--Skolem theorem, $\chi$ has a model whose elements are positive natural numbers, and if $\chi$ has a finite model, then we choose a finite one. For each element $i$, let $t_i$ be the trace with the $e$-set $\{i\}$, the $r$-set $\{j\mid E(i,j)\}$, and the $p$-set $\{1\}$ if $P(i)$ holds and $\emptyset$ otherwise. The set of these traces is a model of~$\chi^\circ$. If the structure is finite, then this set is a finite set of ultimately periodic traces that all start with the empty letter. It is then the set of traces of a finite-state system with one initial state. This proves (b) and one direction of~(a).

  Conversely, let $T$ be a model of~$\chi^\circ$. The elements of the structure are the $e$-sets of the traces in~$T$. The relation $E$ holds for the $e$-sets of $x$ and $y$ if $\F(r_x\land e_y)$ is true, and $P$ holds for the $e$-set of $x$ if $p_x\neq\emptyset$ is true. By the requirement, this does not depend on the choice of $x$ and~$y$. The structure is a model of~$\chi$, which completes the proof of~(a). If $T$ is closed, then the Bound Lemma for $e$ yields a number $N$ such that every $e$-set contains a position smaller than~$N$. Different $e$-sets are disjoint. Hence there are at most $N$ different $e$-sets, and the structure is finite. This proves~(c).
\end{proof}

The proof of part~(c) is simpler than the proof of the Gap Lemma, because the $e$-sets are disjoint and need not form a chain.

The proposition and a theorem of Goldfarb~\cite[Theorem~4]{Goldfarb84} yield Theorem~\ref{thm:intro}. Goldfarb computes from every first-order sentence $\chi$ a sentence $\chi'$ of the kind above with the prefix $\forall\forall\exists$ such that $\chi$ has a model if and only if $\chi'$ has a model, and $\chi$ has a finite model if and only if $\chi'$ has a finite model. By Trakhtenbrot's theorem, one can compute for every machine $\M$ a first-order sentence $\chi_\M$ that has a finite model if and only if $\M$ halts. Let $\iota$ be a sentence that has models, but only infinite ones. For example, $\iota$ can state that a relation is a strict linear order without a greatest element. The sentence $\chi_\M\lor\iota$ always has a model, and it has a finite model if and only if $\M$ halts. We apply Goldfarb's theorem to this sentence and then the proposition. The resulting depth-one sentence has the prefix $\forall\forall\exists$, and it always has a model. If $\M$ halts, then it has a finite-state model with finitely many traces. If $\M$ does not halt, then it has no closed model.

A comparison of the two proofs shows what sets of positions contribute. Goldfarb's sentences describe the natural numbers with a successor relation, and they must ensure that every number has only one successor. The direct way to state this compares three elements and needs three universal quantifiers. Much of his proof replaces the third quantifier by auxiliary elements that represent pairs of numbers. Traces do not have this difficulty. In the proof of \cref{thm:main}, a trace $z$ follows a trace $x$ if the $c$-set of $z$ is equal to the $n$-set of~$x$. The value of $z$ is then determined by~$x$, and two universal quantifiers suffice to require that the sets form a chain with gaps.

The proposition also shows the role of limits. Over arbitrary sets of traces, the sentences $\chi^\circ$ describe infinite structures as well. Over closed sets of traces, they describe only finite ones. Part~(a) of the proposition transfers lower bounds for satisfiability from first-order logic to depth-one sentences. The proof of Theorem~\ref{thm:prefix} uses it for the prefix $\forall\exists\forall$.

\section{Other classes of models}
\label{sec:every}

The sentences $\psi_\M$ yield a short proof that finite-state satisfiability is undecidable. The proof does not use limits, and it applies to every class of models that contains the finite ones. It rests on the fact that no algorithm can distinguish halting from looping, even if its answers on all other machines do not matter. The proof uses only that $\psi_\M$ has no model if $\M$ halts and a finite-state model with finitely many traces if $\M$ loops. The sentences of Mascle and Zimmermann~\cite{MascleZ20} have the same two properties, and the undecidability of finite-state satisfiability therefore follows from their construction as well. With $\psi_\M$, we also obtain the prefix $\forall\forall\exists$.

\begin{proposition}
  \label{fact:machines}
  The machines that halt and the machines that loop are recursively inseparable. That is, no algorithm terminates on every machine, answers ``left'' on every machine that halts, and answers ``right'' on every machine that loops.
\end{proposition}

\begin{proof}
  Suppose that such an algorithm exists. Two-counter machines can simulate Turing machines~\cite{Minsky67}. Hence one can compute from every program $P$ a two-counter machine $\M_P$ that runs $P$ with the text of $P$ as input, enters a cycle if the output is ``left'', and halts if the output is ``right''. Let $P$ be the program that reads a program $Q$ and applies the algorithm to~$\M_Q$. If the algorithm answers ``left'' on~$\M_P$, then $\M_P$ loops, and if it answers ``right'', then $\M_P$ halts. Both answers are wrong.
\end{proof}

\begin{theorem}
  \label{thm:every}
  Let $\mathcal{C}$ be a class of sets of traces that contains all finite sets of the form $T(\K)$, where $\K$ is finite-state. It is undecidable whether a depth-one sentence of the form $\forall x\,\forall y\,\exists z.\,\psi$ has a model in~$\mathcal{C}$.
\end{theorem}

\begin{proof}
  Consider an algorithm for this problem and its answers on the sentences~$\psi_\M$. If $\M$ halts, then the answer is no, because $\psi_\M$ has no model. If $\M$ loops, then the answer is yes, because $\psi_\M$ has a model in~$\mathcal{C}$. By \cref{fact:machines}, such an algorithm does not exist.
\end{proof}

For example, $\mathcal{C}$ can be the class of finite-state models, or the class of $\omega$-regular sets of traces. The latter sets describe finite-state systems with fairness conditions, and they need not be closed.

For finite-state models, the argument can be strengthened to a second proof of \cref{cor:complete}. Given a machine~$\mathcal{N}$, we construct a machine $\M$ that simulates $\mathcal{N}$ and at the same time searches for a finite-state model of~$\psi_\M$. By the recursion theorem, $\M$ can use its own description in this search. If $\mathcal{N}$ halts, then $\M$ enters a cycle. If the search succeeds first, then $\M$ halts. The second case never occurs, because $\psi_\M$ has no model if $\M$ halts. Hence $\M$ does not halt, and $\psi_\M$ is satisfiable. If $\mathcal{N}$ halts, then $\M$ loops, and $\psi_\M$ has a finite-state model with finitely many traces. If $\mathcal{N}$ does not halt, then the search never succeeds, and $\psi_\M$ has no finite-state model.

These proofs do not use limits. \Cref{thm:main} gives different information. It shows directly that $\varphi_\M$ has no closed model if $\M$ does not halt. The same sentence therefore reduces the halting problem to satisfiability in every class of models that contains the finite-state models with finitely many traces and consists of closed sets. Its proof does not cover classes with sets that are not closed. For example, let $\M$ be the machine that stays in the configuration $(q_0,0,0)$ forever. The infinite model of $\varphi_\M$ in the proof of \cref{thm:main} is then $\omega$-regular, although $\M$ does not halt.

\section{Two consequences of the counter reduction}
\label{sec:consequences}

\subparagraph*{The number of states.}
By \cref{cor:bound}, no computable function bounds the number of states of finite-state models. For the sentences $\varphi_\M$, a lower bound can be given directly. If $\M$ halts after $h$ steps, then every finite-state model of $\varphi_\M$ has at least $h+1$ states. To see this, let $T(\K)$ be a model of $\varphi_\M$, and let $s$ be the number of states of~$\K$. The gap of the clock contains a position smaller than $s$ on every trace. Otherwise, the first $s$ states of some run lie outside of the gap. They are not all states of~$\K$, because every trace has a nonempty gap. Hence one of them occurs twice, and $\K$ has a run that repeats the states between the two occurrences forever. Its trace has an empty gap, which is a contradiction. As in the proof of the Gap Lemma, the clock has at most $s$ different $c^3$-sets. The path in the proof of \cref{thm:main}~(b) has $h+1$ traces with different $c^3$-sets, and therefore $s\geq h+1$.

\subparagraph*{Why the reduction uses two universal quantifiers.}
The sentences $\varphi_\M$ have two universal quantifiers. They count with ranks, and a rank is defined only if the sets of a model form a chain. A sentence with the prefix $\forall\exists^+$ cannot require a chain, except in trivial cases. To see this, let $T$ be a model of such a sentence, and let $S$ be the $a$-set of a trace in~$T$. Suppose that $S$ contains a position $i\geq 1$ and does not contain a position $j\geq 1$. Let $T'$ be the set of traces that result from the traces in $T$ if the letters at the positions $i$ and $j$ are exchanged. Then $T'$ is a model, because depth-one formulas do not depend on the order of the positions other than~$0$. The union $T\cup T'$ is also a model, because the sentence starts with its only universal quantifier, and every trace finds its witnesses in the set from which it comes. This model contains the $a$-set $S$ and the $a$-set that results from $S$ by the exchange. The first set contains $i$ and not~$j$, the second set contains $j$ and not~$i$, and neither contains the other.

The construction also preserves finite-state models. If $T=T(\K)$ and $i<j$, unfold $\K$ for $j+1$ states from its initial states. Make one branch for each such finite run and exchange the labels at positions $i$ and $j$. From the last state, continue with the successors it has in $\K$. This finite-state system generates $T'$. Its disjoint union with $\K$ generates $T\cup T'$.
 
\end{document}